\documentclass[aps,prd,preprint,superscriptaddress]{revtex4-2}

\usepackage{ulem}
\usepackage{xcolor}
\usepackage[colorlinks=true]{hyperref}
\usepackage{soul}
\usepackage{booktabs}
\usepackage{mathrsfs}
\usepackage{amssymb}

\usepackage{amsmath,amssymb,color,epsfig}
\allowdisplaybreaks[4]

\newcommand{\be}{\begin{equation}}
\newcommand{\ee}{\end{equation}}
\newcommand{\bea}{\setlength\arraycolsep{2pt} \begin{eqnarray}}
\newcommand{\eea}{\end{eqnarray}}
\newcommand{\nn}{\nonumber}

\def\0{{\sst{(0)}}}
\def\1{{\sst{(1)}}}
\def\2{{\sst{(2)}}}
\def\3{{\sst{(3)}}}
\def\4{{\sst{(4)}}}
\def\5{{\sst{(5)}}}
\def\6{{\sst{(6)}}}
\def\7{{\sst{(7)}}}
\def\8{{\sst{(8)}}}
\def\sst#1{{\scriptscriptstyle #1}}

\begin{document}

\hypersetup{
    linkcolor=blue,
    citecolor=red,
    urlcolor=magenta
}


\title{Odd- and even-parity stability of black holes with purely radial vector fields}



\author{Zhong-Xi Yu}
\email[]{zxy@jnnu.edu.cn}
\affiliation{College of Physics and Electronic Information Engineering, Jining Normal University, Wulanchabu, 012000, China}

\author{Chang Yu}
\affiliation{College of Physics and Electronic Information Engineering, Jining Normal University, Wulanchabu, 012000, China}

\author{Bo Wang}
\affiliation{College of Physics and Electronic Information Engineering, Jining Normal University, Wulanchabu, 012000, China}

\author{Mandula Huhe}
\affiliation{College of Physics and Electronic Information Engineering, Jining Normal University, Wulanchabu, 012000, China}

\author{Hong-Da Lyu}
\email[]{hongdalyu@sdu.edu.cn}
\affiliation{Key Laboratory of Particle Physics and Particle Irradiation (MOE),
Institute of Frontier and Interdisciplinary Science,
Shandong University, Qingdao, Shandong, 266237, China}

\author{Shoulong Li}
\email[Corresponding author: ]{shoulongli@hunnu.edu.cn}
\affiliation{Department of Physics, Key Laboratory of Low Dimensional Quantum Structures and Quantum Control of Ministry of Education, and Institute of Interdisciplinary Studies, Hunan Normal University, Changsha, 410081, China}
\affiliation{Hunan Research Center of the Basic Discipline for Quantum Effects and Quantum Technologies, Hunan Normal University, Changsha 410081, China}


\date{\today}

\begin{abstract}

Compact objects in Hellings-Nordtvedt vector-tensor theory with a bumblebee-type potential provide a promising avenue for probing spontaneous Lorentz symmetry breaking in the strong-field regime. For purely radial vector configurations, the theory admits two classes of exact black-hole solutions with distinct asymptotic geometries, one asymptotically flat and the other global monopole-like, which also characterize the asymptotic behavior of neutron-star exteriors. We perform a full linear perturbation analysis of the coupled metric and vector fields in both the odd- and even-parity sectors and determine the ranges of the Lorentz-violating parameters for which all propagating modes are free from ghost and gradient instabilities. Remarkably, for both classes of black holes, the stability regions encompass the full ranges of the Lorentz-violating parameters allowed by stringent Solar-System tests. These results strengthen the theoretical basis for further using compact objects as strong-field probes of spontaneous Lorentz symmetry breaking.
  
\end{abstract}


\maketitle

\section{Introduction}

Nonminimal interactions between spacetime curvature and additional fields can nontrivially modify the dynamics of general relativity (GR), thereby providing a theoretical framework for investigating how additional gravitational degrees of freedom affect the structure and stability of compact objects in the strong-field regime~\cite{Will:2014kxa,Berti:2015itd,Belenchia:2016bvb,Shankaranarayanan:2022wbx,Heisenberg:2018vsk,Olmo:2019flu,Doneva:2022ewd}. For vector fields, such interactions give rise to a broad class of vector-tensor theories. Two of the simplest nonminimal couplings between a vector field $A$ and spacetime curvature are $A^2 {\cal R}$ and $A^\mu A^\nu {\cal R}_{\mu\nu}$, where ${\cal R}$ and ${\cal R}_{\mu\nu}$ denote the Ricci scalar and the Ricci tensor, respectively. Both interactions enter the Hellings-Nordtvedt (HN) theory~\cite{Hellings:1973zz} with independent coupling constants. For a specific ratio of these constants, the two interactions combine into the Einstein-tensor coupling $A^\mu A^\nu G_{\mu\nu}\equiv A^\mu A^\nu {\cal R}_{\mu\nu}-A^2 {\cal R}/2$, which also appears in more general vector-tensor theories, including generalized Proca theories~\cite{Heisenberg:2014rta,Tasinato:2014eka,Geng:2015kvs,DeFelice:2016yws,Allys:2016jaq,Kimura:2016rzw}.

A richer vacuum structure emerges when the original HN theory is supplemented with a potential. Of particular interest are potentials whose minima occur at nonzero values of $A^2$. The resulting massive HN theory constitutes a bumblebee model of gravity, in which a nonvanishing vector vacuum expectation value selects a preferred spacetime direction and spontaneously breaks Lorentz symmetry~\cite{Kostelecky:2003fs}. A purely radial vector configuration provides a simple realization of this mechanism through a spacelike vacuum expectation value while preserving spherical symmetry.

Exact black-hole solutions and self-consistent neutron-star solutions with purely radial vector fields have been obtained in massive HN theory~\cite{Casana:2017jkc,Luo:2026oxw,Luo:2026duf}. For such configurations, the asymptotic vacuum condition imposes a nontrivial restriction on the two otherwise independent nonminimal couplings, allowing only one of them to be present at a time~\cite{Luo:2026duf}. The Ricci-scalar coupling $A^2{\cal R}$ admits an asymptotically flat black-hole solution whose metric takes the Schwarzschild form up to a redefinition of the mass~\cite{An:2024fzf,Chen:2025ypx,Li:2025tcd,Yu:2025odj,Liu:2026kvm}, whereas the Ricci-tensor coupling $A^\mu A^\nu{\cal R}_{\mu\nu}$ gives rise to a solid-angle deficit analogous to that of a global monopole~\cite{Barriola:1989hx}. These two exact black-hole solutions also describe the asymptotic behavior of the corresponding neutron-star exteriors~\cite{Luo:2026oxw,Luo:2026duf}. In both cases, deviations from GR in the weak-field regime are characterized by a dimensionless Lorentz-violating parameter determined by the nonminimal coupling constant and the asymptotic vector amplitude. Even within the stringent bounds imposed by Solar-System tests~\cite{Casana:2017jkc,Luo:2026duf}, neutron stars can exhibit appreciable deviations from GR in their masses, radii, and moments of inertia, with the two couplings yielding increasingly distinct predictions at high central densities~\cite{Luo:2026oxw,Luo:2026duf}. These findings highlight the considerable potential of compact objects as strong-field probes of spontaneous Lorentz symmetry breaking and offer a promising avenue for distinguishing between the two curvature-vector interactions.

Before pursuing these observational prospects, however, a more fundamental question remains to be addressed. For what ranges of the model parameters are the two classes of exact black-hole solutions free from ghost and gradient instabilities under coupled perturbations of the metric and vector field? In other words, what theoretical constraints can the requirement of dynamical stability impose on spontaneous Lorentz symmetry breaking in the strong-field regime?

In vector-tensor theories, the presence of a dynamical vector field introduces additional degrees of freedom beyond the two tensor polarizations of GR. Nonminimal couplings to spacetime curvature can induce kinetic mixing between gravitational and vector perturbations and alter their propagation speeds, potentially giving rise to ghost and gradient instabilities. The dynamical stability of black holes thus depends sensitively on both the underlying interactions and the background field configurations. A striking example is provided by the charged stealth Schwarzschild black hole arising from the Einstein-tensor coupling~\cite{Chagoya:2016aar}. Despite sharing the same spacetime geometry as the Schwarzschild black hole in GR, this solution is unstable against odd-parity perturbations~\cite{Kase:2018voo}. Even within a given theory, different branches of black-hole solutions can exhibit qualitatively different stability properties. In generalized Proca theories with quartic power-law couplings~\cite{Heisenberg:2017xda,Heisenberg:2017hwb}, for instance, the branch with a nonvanishing radial, or longitudinal, vector component generally suffers from odd-parity instabilities, whereas the branch with a vanishing radial component can satisfy the corresponding stability conditions over a range of model parameters~\cite{Kase:2018voo}. Furthermore, the two parity sectors generally contain different sets of dynamical degrees of freedom, so that stability against odd-parity perturbations does not guarantee stability against even-parity perturbations. In cubic vector Galileon theories, hairy black holes~\cite{Heisenberg:2017xda,Heisenberg:2017hwb} are free from ghost and gradient instabilities in the odd-parity sector~\cite{Kase:2018voo}, yet all the asymptotically flat hairy solutions examined exhibit an angular gradient instability in the even-parity sector~\cite{DeFelice:2024bdq}.

For the two elementary nonminimal couplings in HN theory, the dynamical stability of black holes remains less well understood. In the case of the Ricci-tensor coupling, the odd-parity stability conditions for black holes with a purely temporal vector field were derived in Ref.~\cite{Mai:2024lgk}. More recently, decoupled master equations for both odd- and even-parity perturbations of black holes with a purely radial vector field and global monopole-like asymptotics were obtained under the fixed-norm condition $\delta (A^2)=0$~\cite{Liu:2026cxs}. In massive HN theory, however, the vector norm is dynamically determined by the field equations and can therefore fluctuate around its vacuum value. Such fluctuations vanish identically at linear order in the odd-parity sector but contribute to the even-parity quadratic action through the second derivative of the potential. Identifying the dynamical degrees of freedom in the even-parity sector is particularly nontrivial in the absence of $U(1)$ gauge symmetry, owing to the possible mixing of the longitudinal vector mode with the other dynamical modes~\cite{DeFelice:2024bdq}. The corresponding stability problem for the asymptotically flat branch supported by the Ricci-scalar coupling also remains largely unexplored.

In this work, we investigate the stability of the two classes of black holes with purely radial vector fields in massive HN theory against both odd- and even-parity perturbations. Without imposing the fixed-norm condition $\delta (A^2)=0$, we derive the quadratic action for the coupled metric and vector perturbations, identify the propagating degrees of freedom, and obtain the conditions for the absence of ghost and gradient instabilities along both radial and angular directions. We find that, for both nonminimal couplings, the resulting stability region encompasses the entire range of the corresponding Lorentz-violating parameter allowed by Solar-System tests. 
The paper is organized as follows. In Sec.~\ref{review}, we briefly review the background solutions and introduce the decomposition of metric and vector perturbations. In Secs.~\ref{Odd} and~\ref{Even}, we derive the quadratic Lagrangians for odd- and even-parity perturbations, respectively, and determine the stability conditions for all multipoles throughout the black-hole exterior. Finally, we summarize our results and discuss their physical implications in Sec.~\ref{conclusion}. Throughout this paper, we adopt geometric units with $G=c=1$.

\section{Backgrounds and perturbation decompositions} \label{review}

\subsection{Theory and black-hole backgrounds}

The action for the massive HN theory is given by~\cite{Hellings:1973zz,Kostelecky:2003fs,Luo:2026duf}
\begin{equation}
 S = \frac{1}{16\pi}\int d^4x \sqrt{-g} {\cal L} \,,\label{HN}
\end{equation}
where 
\be
{\cal L} =
{\cal R} 
+ \gamma_1 X {\cal R}
+ \gamma_2 A^\mu A^\nu {\cal R}_{\mu\nu} 
-\frac{1}{4b^2}F^2
- V(X) \,.
\ee
Here, $g$ is the determinant of the metric $g_{\mu\nu}$, $X\equiv A^2$, and $F_{\mu\nu}=2\partial_{[\mu}A_{\nu]}$. The dimensionless constants $\gamma_1$ and $\gamma_2$ characterize the nonminimal couplings to the Ricci scalar and the Ricci tensor, respectively. We adopt the symmetry-breaking potential
\begin{equation}
V(X) = \alpha(\gamma_1^2+\gamma_2^2)\bigl(X-b^2\bigr)^2\,,
\label{potentialfunction}
\end{equation}
where $\alpha$ has dimensions of inverse length squared and $b>0$. For $\alpha>0$ and nonvanishing nonminimal couplings, the potential has a minimum at $X=b^2$, selecting a spacelike vector vacuum and thereby spontaneously breaking Lorentz symmetry. Varying the action~\eqref{HN} with respect to $g^{\mu\nu}$ and $A_\mu$ yields the coupled gravitational and vector field equations
\bea
&&
G_{\mu\nu}
+\gamma_1 \left[ X G_{\mu\nu}
+{\cal R} A_\mu A_\nu
+\left(g_{\mu\nu}\Box-\nabla_\mu\nabla_\nu\right)X \right]
\nonumber\\
&& 
+\gamma_2 \Big[2{\cal R}^{\rho}{}_{(\mu}A_{\nu)}A_\rho
+\frac{1}{2}g_{\mu\nu}\nabla_\rho\nabla_\sigma
\left(A^\rho A^\sigma\right)
+\frac{1}{2}\Box\left(A_\mu A_\nu\right)
\nonumber\\
&& 
-\frac{1}{2}g_{\mu\nu}{\cal R}_{\rho\sigma}A^\rho A^\sigma
-\nabla_\rho\nabla_{(\mu}
\left(A_{\nu)}A^\rho\right) \Big]
+\frac{1}{2}g_{\mu\nu}V
\nonumber\\
&&
-V_X A_\mu A_\nu
-\frac{1}{2b^2}
\left[
F_{\mu\lambda}F_{\nu}{}^{\lambda}
-\frac{1}{4}g_{\mu\nu}F^2
\right] 
=0 \,,
\label{eom1}
\\
&&
\frac{1}{2b^2}\nabla_\mu F^{\mu\nu}
+\gamma_1 {\cal R} A^\nu
+\gamma_2 {\cal R}^{\mu\nu}A_\mu
-V_X A^\nu
=0 \,,
\label{eom2}
\eea
where $V_X\equiv dV/dX$, and $\Box\equiv\nabla_\mu\nabla^\mu$, with $\nabla_\mu$ denoting the covariant derivative associated with $g_{\mu\nu}$. Parentheses and square brackets denote symmetrization and antisymmetrization, respectively.

We are interested in static and spherically symmetric black holes for which spontaneous Lorentz symmetry breaking is realized through a purely radial vector field. The background metric and vector field take the form
\be
ds^2 = - h(r) dt^2 + \frac{dr^2}{f(r)}  + r^2 (d\theta^2 + \sin^2\theta d\varphi^2)  \,,  \label{metric}  
\ee
together with a purely radial vector field
\be
A_{(1)} =  b\phi(r) dr \,,\quad \textup{with}\quad X = b^2 \phi^2 f \,. \label{vectoransatz}
\ee
Since $F_{\mu\nu}=0$ for this configuration, the vector field equation~\eqref{eom2} reduces to
\be
\gamma_1{\cal R}+\gamma_2{\cal R}^{r}{}_{r}-V_X=0 \,.\nn
\label{radialvectoreom}
\ee
As shown in Ref.~\cite{Luo:2026duf}, imposing the asymptotic vacuum condition $X\to b^2$ as $r\to\infty$, together with the background field equations, excludes the simultaneous presence of the two nonminimal couplings for the class of solutions considered here. This leaves two distinct cases, characterized by the dimensionless Lorentz-violating parameters $\ell_1$ and $\ell_2$, respectively,
\bea
{\rm Case\ I}\ (A^2{\cal R}):&\quad& \gamma_2 = 0 \,,\quad \ell_1 = \gamma_1 b^2 \,, \\
{\rm Case\ II}\ (A^\mu A^\nu {\cal R}_{\mu\nu}):&\quad& \gamma_1 = 0 \,,\quad \ell_2 = \gamma_2 b^2 \,.
\eea
The corresponding exact black-hole solutions are given by~\cite{Casana:2017jkc,Luo:2026duf}
\bea
\hspace{-0.5cm}\textup{Case I}: && h = 1-\frac{2M_1}{(1+\ell_1)r} \,,\quad \phi^{-2}=f=h \,, \label{inftycond1} \\
\hspace{-0.5cm}\textup{Case II}: && h = 1-\frac{2M_2}{\sqrt{1+\ell_2}\,r} \,,\quad \phi^{-2}=f=\frac{h}{1+\ell_2} \,, \label{inftycond2}
\eea
where $M_i$ denotes the Noether mass of the corresponding black hole. Case I describes an asymptotically flat Schwarzschild geometry with a rescaled mass, whereas Case II exhibits global monopole-like asymptotics. Despite their distinct geometries, both solutions satisfy $\phi^{-2}=f$ throughout the black-hole exterior, so that
\be
F_{\mu\nu}=0 \,,\qquad X=b^2 \,,\qquad V=V_X=0 \,.\nn
\label{backgroundvacuum}
\ee

\subsection{Perturbation decomposition}
\label{sec:perturbation_decomposition}

Since the pioneering works of Regge and Wheeler~\cite{Regge:1957td} and Zerilli~\cite{Zerilli:1970se}, the decomposition of perturbations into odd- and even-parity sectors has been widely employed to investigate the linear stability of static and spherically symmetric black holes. This formalism has also been applied to a variety of modified theories of gravity, including higher-curvature theories~\cite{DeFelice:2011ka,Motohashi:2011pw}, scalar-tensor theories~\cite{Kobayashi:2012kh,Kobayashi:2014wsa,Ogawa:2015pea,Ganguly:2017ort}, vector-tensor theories~\cite{Kase:2018voo,Kase:2018owh,Tsujikawa:2021typ,Mai:2024lgk,DeFelice:2024bdq}, and scalar-vector-tensor theories~\cite{Gannouji:2021oqz,Kase:2023kvq}.

Following the standard decomposition of perturbations, we consider linear perturbations of the metric and vector field about the static and spherically symmetric backgrounds described by Eqs.~\eqref{metric} and~\eqref{vectoransatz},
\be
g_{\mu\nu}\to g_{\mu\nu}+\epsilon h_{\mu\nu}\,,\qquad A_\mu\to A_\mu+\epsilon\,\delta A_\mu\,,
\ee
where $\epsilon$ is a perturbation parameter. According to their transformation properties on the two-sphere, the components of $h_{\mu\nu}$ and $\delta A_\mu$ can be classified into scalars, covectors, and symmetric tensors. We use $a,b=\theta,\varphi$ for angular indices and denote the metric, covariant derivative, and volume form of the unit two-sphere by $\Omega_{ab}=\mathrm{diag}(1,\sin^2\theta)$, $D_a$, and $E_{ab}$, respectively, with $E_{\theta\varphi}=\sin\theta$. The angular dependence of the perturbations can be expanded in terms of the spherical harmonics $Y_{lm}(\theta,\varphi)$ and their covariant derivatives. Under the parity transformation $(\theta,\varphi)\to(\pi-\theta,\varphi+\pi)$, the spherical harmonics transform as 
\be
Y_{lm}(\pi-\theta,\varphi+\pi)=(-1)^lY_{lm}(\theta,\varphi) \,. \nn
\ee
For a given $l$, perturbations with parity $(-1)^l$ and $(-1)^{l+1}$ are referred to as even-parity (polar) and odd-parity (axial) perturbations, respectively. Hereafter, we use $\sum_{l,m}$ to denote $\sum_{l=0}^{\infty}\sum_{m=-l}^{l}$ and suppress the dependence of the perturbation amplitudes on $t$ and $r$.

The components $h_{tt}$, $h_{tr}$, $h_{rr}$, $\delta A_t$, and $\delta A_r$ transform as scalars on the two-sphere and hence contribute only to the even-parity sector. They can be decomposed as
\bea
h_{tt}&=&-h\sum_{l,m}H_{0,lm}Y_{lm}\,,\quad
h_{tr}=\sum_{l,m}H_{1,lm}Y_{lm}\,,\nonumber \\ 
h_{rr}&=&f^{-1}\sum_{l,m}H_{2,lm}Y_{lm}\,,\quad
\delta A_t=b\sum_{l,m}\Phi_{1,lm}Y_{lm}\,,\nonumber \\ 
\delta A_r&=&b\sum_{l,m}\Phi_{2,lm}Y_{lm}\,.
\label{eq:scalar_decomposition}
\eea

The components $h_{ta}$, $h_{ra}$, and $\delta A_a$ transform as covectors on the two-sphere. For $l\geq1$, they can be decomposed in terms of the even- and odd-parity vector harmonics $D_aY_{lm}$ and $-E_a{}^bD_bY_{lm}$, respectively, as
\bea
h_{ta}&=&\sum_{l,m}\left(j_{t,lm}D_aY_{lm}-h_{0,lm}E_a{}^bD_bY_{lm}\right)\,,\nonumber\\
h_{ra}&=&\sum_{l,m}\left(j_{r,lm}D_aY_{lm}-h_{1,lm}E_a{}^bD_bY_{lm}\right)\,,\nonumber\\
\delta A_a&=&b\sum_{l,m}\left(\Phi_{3,lm}D_aY_{lm}-\Psi_{lm}E_a{}^bD_bY_{lm}\right)\,.
\label{eq:vector_decomposition}
\eea
Since $E_{ab}$ changes sign under parity, $j_{t,lm}$, $j_{r,lm}$, and $\Phi_{3,lm}$ belong to the even-parity sector, whereas $h_{0,lm}$, $h_{1,lm}$, and $\Psi_{lm}$ belong to the odd-parity sector. Explicitly, the odd-parity vector harmonic is given by
\be
-E_a{}^bD_bY_{lm}=\left(-\frac{1}{\sin\theta}\,\partial_\varphi Y_{lm},\,\sin\theta\,\partial_\theta Y_{lm}\right)\,.\nn
\ee

The remaining components $h_{ab}$ transform as a symmetric tensor on the two-sphere and can be decomposed as
\be
h_{ab}=\sum_{l,m}(r^2K_{lm}\Omega_{ab} +F_{lm} D_aD_b -h_{2,lm} E_{(a}{}^cD_{b)}D_c)Y_{lm}\,. 
\label{eq:tensor_decomposition}
\ee
Here $K_{lm}$ and $F_{lm}$ belong to the even-parity sector, whereas $h_{2,lm}$ belongs to the odd-parity sector.

For $l\geq2$, the three tensor harmonics are linearly independent. We adopt the Regge--Wheeler gauge,
\be
h_{2,lm}=0\,,\quad j_{t,lm}=j_{r,lm}=F_{lm}=0\,.
\label{eq:RW_gauge}
\ee
These conditions fully fix the coordinate freedom (see Appendix~\ref{app:gauge}), leaving three odd-parity perturbation variables $h_{0,lm}$, $h_{1,lm}$, and $\Psi_{lm}$, and seven even-parity perturbation variables $H_{0,lm}$, $H_{1,lm}$, $H_{2,lm}$, $K_{lm}$, $\Phi_{1,lm}$, $\Phi_{2,lm}$, and $\Phi_{3,lm}$. For $l=1$, the identity $D_aD_bY_{1m}=-\Omega_{ab}Y_{1m}$ implies that the odd-parity tensor harmonic vanishes and that the even-parity angular metric perturbation depends only on the combination $r^2K_{1m}-F_{1m}$. For $l=0$, $D_aY_{00}=0$, so only even-parity perturbations exist. We fix the gauge separately for these two cases below. 

Since the background value of $X=b^2$ is constant, its linear perturbation $\delta X$ is gauge invariant. Therefore, imposing $\delta X=0$ would introduce an additional physical constraint. We do not impose this restriction in the following analysis. Spherical symmetry and parity invariance ensure that the odd- and even-parity sectors decouple in the quadratic Lagrangian. We begin with the odd-parity sector.

\section{Odd parity}\label{Odd}

For a purely radial background vector, odd-parity perturbations provide a particularly direct way to isolate the effect of the curvature couplings. In the Regge-Wheeler gauge~\cite{Regge:1957td}, the odd-parity metric and vector perturbations take the form
\begin{widetext}
\be
h_{\mu\nu}^{\mathrm{odd}}=\sum_{l,m}
\begin{pmatrix}
0 & 0 &\ -\dfrac{h_{0,lm}}{\sin\theta}\,\partial_\varphi \ &\ h_{0,lm}\sin\theta\,\partial_\theta  \\[6pt]
0 & 0 &\ -\dfrac{h_{1,lm}}{\sin\theta}\,\partial_\varphi \ &\ h_{1,lm}\sin\theta\,\partial_\theta  \\[6pt]
\ast & \ast & 0 & 0 \\[4pt]
\ast & \ast & 0 & 0
\end{pmatrix}
Y_{lm}\,,
\quad
\delta A_\mu^{\mathrm{odd}}=b\sum_{l,m}\Psi_{lm}
\begin{pmatrix}
0 \\[4pt]
0 \\[4pt]
-\dfrac{\partial_\varphi }{\sin\theta} \\[6pt]
\sin\theta\,\partial_\theta 
\end{pmatrix}
Y_{lm}\,.
\label{axialA}
\ee
\end{widetext}
The asterisks denote entries fixed by symmetry. The sum starts at $l=1$, for which the odd tensor harmonic vanishes and the metric retains a residual gauge freedom.

The form of Eq.~\eqref{axialA} has an immediate consequence for the vector potential. Since the background vector is purely radial, the linear perturbation of its norm reduces to
\be
\delta X=2A^r\delta A_r-(A^r)^2h_{rr}=0\,,
\ee
where both terms vanish separately. On both backgrounds, $\phi=1/\sqrt f$ and $V=V_X=0$, so the only possible quadratic contribution from the potential is proportional to $V_{XX}(\delta X)^2$. The odd modes are therefore insensitive to $V_{XX}$ even when the potential has a nonzero curvature at its minimum. This argument does not extend to even parity, where both $\delta A_r$ and $h_{rr}$ can fluctuate.

Expanding Eq.~\eqref{HN} to second order in $\epsilon$, using the angular integrals in Appendix~\ref{app:harmonic_integrals}, and integrating by parts in $t$ and $r$, we obtain
\be
S=S_0+\epsilon^2\sum_{l,m}\frac{l(l+1)}{32\pi}\int dt\,dr\,L_{lm}^{\mathrm{odd}}+\mathcal O(\epsilon^3)\,,
\ee
where $S_0$ is the background action. We suppress the indices $lm$ on the perturbation amplitudes. For the two solutions~\eqref{inftycond1} and~\eqref{inftycond2}, we can write the quadratic Lagrangian density in a common form, with $\ell_1\ell_2=0$ understood throughout,
\bea
L_{lm}^{\mathrm{odd}} &=& \sqrt{\frac{h}{f}}\Bigg[
\frac{f(1+\ell_1+\ell_2)}{h}\left(\dot h_1-h_0'+\frac{2h_0}{r}\right)^2 +\frac{\dot\Psi^2}{h} \nn\\
&&{}-\frac{2\ell_2\sqrt f}{h}\dot\Psi\left(\dot h_1-h_0'+\frac{2h_0}{r}\right)
-\frac{\Psi^2}{r^2}\Big(l(l+1) \nonumber\\
&&{}-\frac{2\ell_2^2}{1+\ell_2}\Big)
+\frac{(l-1)(l+2)}{r^2}\Big(2\ell_2\sqrt f\,h_1\Psi  \nonumber\\
&&{}+ \frac{1+\ell_1}{h}h_0^2 -f(1+\ell_1+\ell_2)h_1^2\Big)
-f\Psi'^2 
\Bigg]\,,
\label{odd_action_original}
\eea
where a dot and a prime denote derivatives with respect to $t$ and $r$, respectively. The two couplings enter Eq.~\eqref{odd_action_original} in qualitatively different ways. For $\ell_2=0$, the Ricci-scalar coupling simply rescales the gravitational part of the Lagrangian. For $\ell_2\ne0$, the Ricci-tensor coupling mixes the two fields through both a time derivative coupling and an algebraic term proportional to $h_1\Psi$. Completing the square in the time derivatives suggests the field redefinition
\be
\widetilde h_1=h_1-\frac{\ell_2}{(1+\ell_1+\ell_2)\sqrt f}\,\Psi\,.
\label{odd_h1_shift}
\ee
Substituting Eq.~\eqref{odd_h1_shift} into Eq.~\eqref{odd_action_original} and using $\ell_1\ell_2=0$, we obtain
\bea
L_{lm}^{\mathrm{odd}} &=& \sqrt{\frac{h}{f}}\Bigg[
\frac{f(1+\ell_1+\ell_2)}{h}\left(\dot{\widetilde h}_1-h_0'+\frac{2h_0}{r}\right)^2 -f\Psi'^2 \nn\\
&&
+\frac{(l-1)(l+2)}{r^2}\Big(\frac{1+\ell_1}{h}h_0^2 -f(1+\ell_1+\ell_2)\widetilde h_1^2\Big) \nn\\
&&
+\Big(1-\frac{\ell_2^2}{1+\ell_1+\ell_2}\Big)\left(\frac{\dot\Psi^2}{h}-\frac{l(l+1)}{r^2}\Psi^2\right) \Bigg] \,.
\label{odd_action_diagonal}
\eea
Remarkably, the same shift cancels the $h_1\Psi$ term as well. Since $h_1'$ is absent from Eq.~\eqref{odd_action_original}, the radial dependence of the shift generates no derivative coupling. The decoupling is thus exact at quadratic order for every $l\geq1$. The effect of the mixing survives in the common coefficient of the vector kinetic and angular terms, while the radial gradient term is unchanged. It is important to note, however, that the terms proportional to $(l-1)(l+2)$ in Eq.~\eqref{odd_action_diagonal} vanish identically for $l=1$, thereby altering the constraint structure of the metric sector. We therefore consider the modes with $l\geq2$ and $l=1$ separately.

\subsection{Modes with $l\geq2$}

To eliminate $h_0$ and $\widetilde h_1$ algebraically, we introduce an auxiliary field $\chi$ and replace the first term in $L_{lm}^{\mathrm{odd}}$ by
\bea
&&(1+\ell_1+\ell_2)\sqrt{\frac fh}\left(\dot{\widetilde h}_1-h_0'+\frac{2h_0}r\right)^2 \nn \\
&&\Rightarrow 2\chi\left(\dot{\widetilde h}_1-h_0'+\frac{2h_0}r\right)
-\frac{\sqrt{h/f}}{1+\ell_1+\ell_2}\chi^2\,.
\label{odd_auxiliary}
\eea
Eliminating $\chi$ recovers Eq.~\eqref{odd_action_diagonal}. Instead, we integrate by parts to transfer the derivatives of $h_0$ and $\widetilde h_1$ to $\chi$. Varying the resulting action with respect to the metric amplitudes gives
\bea
\widetilde h_1 &=& -\frac{r^2\dot\chi}{(l-1)(l+2)(1+\ell_1+\ell_2)\sqrt{hf}} \,, \nn \\
h_0 &=& -\frac{r^2\sqrt{hf}}{(l-1)(l+2)(1+\ell_1)}\left(\chi'+\frac{2\chi}{r}\right) \,.
\label{odd_constraints}
\eea
Substituting Eq.~\eqref{odd_constraints} into the auxiliary-field action and integrating the $\chi\chi'$ term by parts in $r$, we obtain the reduced quadratic Lagrangian for $\vec{\chi}=(\chi,\Psi)^{\rm T}$,
\be
L_{lm}^{\mathrm{odd}}=\dot{\vec{\chi}}^{\rm T}\mathbf K\dot{\vec{\chi}}+(\vec{\chi}')^{\rm T}\mathbf G\vec{\chi}'+\vec{\chi}^{\rm T}\mathbf M\vec{\chi} \,.
\label{odd_matrix_action}
\ee
The two independent kinetic terms identify the propagating degrees of freedom whenever $\mathbf K$ is nonsingular. The field $\chi$, introduced as an auxiliary variable, now carries the odd gravitational mode, while $\Psi$ describes the transverse vector mode. All three matrices are diagonal, with entries
\bea
K_{11}&=&\frac{r^2}{(l-1)(l+2)(1+\ell_1+\ell_2)\sqrt{hf}}\,,\nn\\
K_{22}&=&\frac{1}{\sqrt{hf}}\left(1-\frac{\ell_2^2}{1+\ell_1+\ell_2}\right)\,,\nn\\
G_{11}&=&-\frac{r^2\sqrt{hf}}{(l-1)(l+2)(1+\ell_1)}\,,\nn\\
G_{22}&=&-\sqrt{hf}\,,\nn\\
M_{11}&=&\frac{2r(\sqrt{hf})'-2\sqrt{hf}}{(l-1)(l+2)(1+\ell_1)}
-\frac{\sqrt{h/f}}{1+\ell_1+\ell_2}\,,\nn\\
M_{22}&=&-\frac{h\,l(l+1)}{r^2}K_{22}\,.
\label{odd_M}
\eea

\paragraph{No-ghost conditions.}
In the exterior ($h,f>0$), positive definiteness of $\mathbf K$ requires
\be
K_{11}>0 \,, \quad K_{22}>0 \,.
\label{odd_no_ghost}
\ee

\paragraph{Radial gradient stability.}
The equations of motion derived from Eq.~\eqref{odd_matrix_action} are
\be
\mathbf K\ddot{\vec{\chi}}+(\mathbf G\vec{\chi}')'-\mathbf M\vec{\chi}=0 \,.
\label{odd_matrix_eom}
\ee
For a local wave proportional to $e^{i(kr-\omega t)}$, the leading terms at fixed $l$ and large $|k|$ give
\be
\det\left(\omega^2\mathbf K+k^2\mathbf G\right)=0 \,.
\ee
A static observer measures $c_r^2=\omega^2/(hf k^2)$. The absence of radial gradient instabilities requires
\be
c_{r,\chi}^2=-\frac{G_{11}}{hfK_{11}}>0 \,, \quad
c_{r,\Psi}^2=-\frac{G_{22}}{hfK_{22}}>0 \,.
\label{odd_radial_speeds}
\ee
Given Eq.~\eqref{odd_no_ghost}, the first inequality requires $1+\ell_1>0$, and the second holds automatically.

\paragraph{Angular gradient stability.}
At fixed radius and radial wave number, the leading dispersion relation as $l\to\infty$ is
\be
\det\left(\omega^2\mathbf K+\mathbf M\right)=0 \,.
\ee
The local angular wave number is $\sqrt{l(l+1)}/r$. Using Eq.~\eqref{odd_M}, we obtain
\bea
c_{\Omega,\chi}^2&=&-\lim_{l\to\infty}\frac{r^2M_{11}}{h\,l(l+1)K_{11}}=1\,,\\
c_{\Omega,\Psi}^2&=&-\lim_{l\to\infty}\frac{r^2M_{22}}{h\,l(l+1)K_{22}}=1\,.
\label{odd_angular_speeds}
\eea
Both squared speeds are positive, so angular propagation imposes no additional bound.

\paragraph{Stability at finite $l$.}
The preceding tests probe short wavelengths and leave open the possibility of an instability at finite $l$. In particular, the sign of the gravitational contribution to the energy is obscured by the derivative of $\sqrt{hf}$ in $M_{11}$. Its origin is transparent in Eq.~\eqref{odd_constraints}. Eliminating $h_0$ produces a complete square, which we retain by leaving the $\chi\chi'$ term unintegrated. Up to the overall positive normalization, the canonical energy density is $K_{11}\dot\chi^2+K_{22}\dot\Psi^2+\mathcal E_{\mathrm{sp}}$, where
\be
\begin{aligned}
{\cal E}_{\mathrm{sp}}={}&-G_{11}\left(\chi'+\frac{2\chi}r\right)^2
+\frac{\sqrt{h/f}}{1+\ell_1+\ell_2}\chi^2\\
&-G_{22}\Psi'^2+\frac{h\,l(l+1)}{r^2}K_{22}\Psi^2\,.
\end{aligned}
\ee
Under the no-ghost~\eqref{odd_no_ghost} and radial gradient stability~\eqref{odd_radial_speeds} conditions, all terms in the energy density are nonnegative. The total canonical energy is
\be
E=\int_{r_{\rm h}}^\infty dr\,\left(K_{11}\dot\chi^2+K_{22}\dot\Psi^2+{\cal E}_{\mathrm{sp}}\right)\,.
\ee
Using the equations of motion, we obtain
\be
\frac{dE}{dt}=-2\left[G_{11}\dot\chi\left(\chi'+\frac{2\chi}{r}\right)+G_{22}\dot\Psi\Psi'\right]_{r_{\rm h}}^\infty\,.
\label{odd_energy_balance}
\ee
For boundary conditions admitting no net energy influx into the black-hole exterior, we have $dE/dt\leq0$. The positivity of $E$ then excludes exponentially growing finite-energy modes for all $l\geq2$. Thus, the stability conditions derived in the short-wavelength limit are also sufficient to exclude such instabilities at finite $l$.

\subsection{Mode with $l=1$}

The elimination of $h_0$ and $\widetilde h_1$ through Eq.~\eqref{odd_constraints} involves division by $(l-1)(l+2)$ and is therefore no longer valid for $l=1$. In this case, the algebraic terms proportional to $(l-1)(l+2)$ in Eq.~\eqref{odd_action_diagonal} vanish identically. Consequently, in the auxiliary-field formulation~\eqref{odd_auxiliary}, both $h_0$ and $\widetilde h_1$ act as Lagrange multipliers. Varying the action with respect to $\widetilde h_1$ and $h_0$ before fixing the residual gauge freedom yields
\be
\dot\chi=0 \,, \qquad \chi'+\frac{2\chi}{r}=0 \,,
\label{odd_dipole_constraint}
\ee
so that $\chi=C/r^2$ with $C$ constant. The metric sector thus carries no propagating degree of freedom. After deriving the constraints, we use the residual odd-parity gauge freedom to set $\widetilde h_1=0$.

Substituting $l=1$ into Eq.~\eqref{odd_action_diagonal} and omitting the stationary metric contribution gives
\be
L_{1m}^{\mathrm{odd}}=\frac{1}{\sqrt{hf}}\left(1-\frac{\ell_2^2}{1+\ell_2}\right)
\left(\dot\Psi^2-\frac{2h}{r^2}\Psi^2\right)-\sqrt{hf}\,\Psi'^2\,.
\label{odd_dipole_action}
\ee
The action for this mode carries the prefactor $1/(16\pi)$ for each $m$. The no-ghost and radial gradient conditions are
\be
K_{22}>0\,,\quad
c_{r,\Psi}^2=-\frac{G_{22}}{hfK_{22}}>0\,.
\ee
The vector dipole is therefore the sole propagating odd mode at $l=1$. Its energy is precisely the vector part of the preceding energy functional evaluated at $l=1$ and is positive under the same conditions. Thus $l=1$ imposes no further constraint.

\subsection{Stability conditions for the black hole solutions}

\subsubsection{Case I: $A^2{\cal R}$}

For $\ell_2=0$, the vector kinetic coefficient is positive throughout the exterior. The gravitational no-ghost condition $K_{11}>0$ gives
\be
\ell_1>-1 \,.
\label{odd_case_I_bound}
\ee
Both modes propagate at the local speed of light,
\be
c_{r,\chi}^2=c_{r,\Psi}^2=c_{\Omega,\chi}^2=c_{\Omega,\Psi}^2=1\,.
\ee
Thus Eq.~\eqref{odd_case_I_bound} alone ensures positive energy for every propagating odd-parity mode, including the vector mode with $l=1$.

\subsubsection{Case II: $A^\mu A^\nu {\cal R}_{\mu\nu} $}

For the Ricci-tensor coupling, $\ell_1=0$. The background solution~\eqref{inftycond2} requires $1+\ell_2>0$, which ensures $K_{11}>0$. The vector no-ghost condition $K_{22}>0$ in Eq.~\eqref{odd_no_ghost} then gives
\be
\frac{1-\sqrt5}{2}<\ell_2<\frac{1+\sqrt5}{2}\,.
\label{odd_case_II_bound}
\ee
The radial speeds satisfy
\be
c_{r,\chi}^2=1+\ell_2 \,, \quad c_{r,\Psi}^2=\frac{1+\ell_2}{1+\ell_2-\ell_2^2} \,.
\label{odd_case_II_speeds}
\ee
The positivity of $c_{r,\chi}^2$ is guaranteed by the background condition $1+\ell_2>0$, whereas the requirement $c_{r,\Psi}^2>0$ reproduces the no-ghost condition~\eqref{odd_case_II_bound}. In contrast to Case~I, both modes generally propagate at speeds different from the local speed of light in the radial direction, while their angular propagation speeds remain unity. In particular, the vector mode exhibits superluminal radial propagation for any nonzero $\ell_2$ within the interval~\eqref{odd_case_II_bound}. Thus, Eq.~\eqref{odd_case_II_bound} alone ensures positive energy for every propagating odd-parity mode with $l\geq1$.

\section{Even parity}\label{Even}

In the odd-parity sector, the purely radial background forces $\delta X$ to vanish identically. The even-parity sector allows us to address two questions left open by that analysis. Does a fluctuation of the vector norm propagate independently of the gravitational and electric modes? If so, does its stability further restrict the curvature couplings?

In the Regge-Wheeler gauge~\cite{Regge:1957td,Zerilli:1970se}, the even-parity perturbations take the form
\begin{widetext}
\be
h_{\mu\nu}^{\mathrm{even}}=\sum_{l,m}
\begin{pmatrix}
-hH_{0,lm}&H_{1,lm}&0&0\\
H_{1,lm}&f^{-1}H_{2,lm}&0&0\\
0&0&r^2K_{lm}&0\\
0&0&0&r^2K_{lm}\sin^2\theta
\end{pmatrix}Y_{lm}\,,
\quad
\delta A_\mu^{\mathrm{even}}=b\sum_{l,m}
\begin{pmatrix}
\Phi_{1,lm}\\
\Phi_{2,lm}\\
\Phi_{3,lm}\partial_\theta \\
\Phi_{3,lm}\partial_\varphi
\end{pmatrix}
Y_{lm}\,.
\label{polarg}
\ee
\end{widetext}
Both the radial vector perturbation and the radial metric perturbation now contribute to $\delta X$. Since the background value $X=b^2$ is constant, an infinitesimal coordinate transformation leaves $\delta X$ invariant. With $\phi=1/\sqrt f$, we obtain
\be
\frac{\delta X}{b^2}=\sum_{l,m}\sigma_{lm}Y_{lm}\,,\quad
\sigma_{lm}=2\sqrt f\,\Phi_{2,lm}-H_{2,lm}\,.
\label{polar_norm}
\ee
Thus, imposing the fixed-norm condition $\delta X=0$ as in Ref.~\cite{Liu:2026cxs} would constrain $\Phi_2$ and $H_2$ even after the coordinate freedom has been fixed. We retain $\sigma_{lm}$ and determine its dynamical role from the reduced action.

Expanding the action~\eqref{HN} to second order in $\epsilon$ and performing the angular integrations using the identities in Appendix~\ref{app:harmonic_integrals}, we obtain
\be
S=S_0+\frac{\epsilon^2}{32\pi}\sum_{l,m}\int dt\,dr\,L_{lm}^{\mathrm{even}}
+{\cal O}(\epsilon^3)\,.
\label{polar_action_normalization}
\ee
Although $V=V_X=0$ on the background, the potential contributes $-2\alpha(\ell_1^2+\ell_2^2)r^2\sqrt{h/f}\,\sigma_{lm}^2$ to $L_{lm}^{\mathrm{even}}$ through the term proportional to $V_{XX}(\delta X)^2$. We suppress the indices $lm$ and use Eq.~\eqref{polar_norm} to express $\Phi_2$ in terms of $\sigma$ and $H_2$,
\begin{equation}
\Phi_2=\frac{\sigma+H_2}{2\sqrt f}.
\label{polar_radial_amplitude}
\end{equation}
The two couplings differ already at the level of the lapse constraint. In Case~I the vector field enters this constraint only through $\sigma$, whereas in Case~II the angular amplitude $\Phi_3$ also enters explicitly. We therefore reduce the two actions separately.

\subsection{Case I: $A^2{\cal R}$}

Setting $\ell_2=0$ in Eq.~\eqref{HN}, we obtain the quadratic Lagrangian
\begin{widetext}
\begin{align}
L_{lm}^{\mathrm{even}}={}&(1+\ell_1)L_{\rm GR}+L_{F^2}
-2\alpha\ell_1^2r^2\sqrt{\frac{h}{f}}\,\sigma^2
+2\ell_1r^2\sqrt{\frac{h}{f}}\,\Bigg\{
\frac{\dot\sigma}{h}\bigg[
\left(\frac{2f}{r}+\frac{fh'}{2h}+\frac{f'}{2}\right)H_1
\nonumber\\
&
{}+fH_1'-\dot H_2-2\dot K\bigg]
+f\sigma'\bigg[
H_0'+2K'+\frac{\dot H_1}{h}
+\frac{h'}{2h}(H_0-H_2)+\frac{2}{r}(K-H_2)\bigg]
\nonumber\\
&+\frac{\sigma}{r^2}\bigg[
\bigl(l(l+1)+1-f-rf'\bigr)H_0
+
\left(l(l+1)+1-f-\frac{rfh'}{h}\right)H_2\bigg]
\nonumber\\
&+\sigma K\left[
\frac{l(l+1)}{r^2}-\frac{f'}{r}-\frac{fh'}{rh}
-\sqrt{\frac{f}{h}}\left(\sqrt{\frac{f}{h}}\,h'\right)'
\right]+\bigg(
\frac{2(1-f)}{r^2}-\frac{2f'}{r}-\frac{2fh'}{rh}
\nonumber\\
&
-\frac{fh''}{h}-\frac{f'h'}{2h}
+\frac{f(h')^2}{2h^2}
\bigg)
\left[
\frac{(\sigma-H_2)^2}{4}
-\frac{(\Phi_1-\sqrt f\,H_1)^2}{h}
+\frac{l(l+1)}{r^2}\Phi_3^2
\right]\Bigg\} \,,
\label{polar_original_I}
\end{align}
\end{widetext}
where $L_{\rm GR}$ and $L_{F^2}$ are given in Eqs.~\eqref{polar_gr_explicit}--\eqref{polar_case_I_maxwell}. In the odd sector the Ricci-scalar coupling merely rescales the gravitational action. Here it also couples $\dot\sigma$ to $\dot H_2$ and $\dot K$. These mixed terms alone do not determine whether $\sigma$ propagates.
The Regge-Wheeler gauge completely fixes the even-parity coordinate freedom for $l\geq2$. We specify the residual gauge choices for $l=1$ and $l=0$ separately.

\subsubsection{Modes with \texorpdfstring{$l\geq2$}{l >= 2}}

Varying Eq.~\eqref{polar_original_I} with respect to $H_0$ gives
\bea
&&[(rf)'-1]H_0+2frH_2'
+\bigl[l(l+1)+1+(rf)'\bigr]H_2
\nonumber\\
&&
+\bigl[l(l+1)-2(rf)'\bigr]K-2fr^2K''
-r(6f+rf')K'
\nonumber\\
&&
+\frac{\ell_1}{1+\ell_1}\bigg(
2\bigl[l(l+1)+1-(rf)'\bigr]\sigma
-2fr^2\sigma''
\nonumber\\
&&
-r(4f+rf')\sigma'
\bigg)=0.
\label{polar_case_I_raw_lapse}
\eea
Unlike the odd-parity constraint, Eq.~\eqref{polar_case_I_raw_lapse} contains second radial derivatives of two amplitudes, $K$ and $\sigma$. Solving directly for either would require radial integration. Following the strategy used for even-parity perturbations in scalar-tensor theories~\cite{Kobayashi:2014wsa}, we instead collect $H_2'$, $K''$, and $\sigma''$ into the derivative of a single combination,
\be
\begin{aligned}
\psi={}&2fr(H_2-rK')+r[1+l(l+1)-3f]K\\
&+\frac{\ell_1r}{1+\ell_1}\bigl[(1+l(l+1)-f)\sigma-2fr\sigma'\bigr]\,.
\end{aligned}
\label{polar_case_I_constraint_variable}
\ee
On the background~\eqref{inftycond1}, $(rf)'=1$, so the term proportional to $H_0$ vanishes and Eq.~\eqref{polar_case_I_raw_lapse} reduces to
\begin{equation}
\psi'+l(l+1)\left[
H_2-rK'+\frac{\ell_1}{1+\ell_1}(\sigma-r\sigma')
\right]=0.
\label{polar_case_I_lapse_identity}
\end{equation}
Solving Eqs.~\eqref{polar_case_I_constraint_variable} and~\eqref{polar_case_I_lapse_identity} for $K$ and $H_2$ gives
\begin{align}
K&=\frac{l(l+1)\psi+2fr\psi'}{r\,l(l+1)\bigl[1+l(l+1)-3f\bigr]}
-\frac{\ell_1}{1+\ell_1}\sigma ,
\label{polar_lapse_I}\\
H_2&=rK'-\frac{\psi'}{l(l+1)}
-\frac{\ell_1}{1+\ell_1}(\sigma-r\sigma').
\label{polar_case_I_radial_metric}
\end{align}
Substituting these expressions removes the term linear in $H_0$. Since $\mathcal R=0$ and $f+rfh'/h=1$, varying $H_1$ gives
\bea
H_1&=&-\frac{r}{l(l+1)}\bigg[2\dot H_2+\left(\frac{rh'}h-2\right)\dot K-2r\dot K'\nn\\
&&\quad+\frac{\ell_1r}{1+\ell_1}\left(\frac{h'}h\dot\sigma-2\dot\sigma'\right)\bigg]\,.\label{polar_shift_I}
\eea

The remaining obstacle is the radial derivative of $\Phi_1$ in the electric field. As in the odd sector, an auxiliary field allows us to transfer this derivative to a dynamical variable. We introduce an auxiliary field $\zeta$ in Eq.~\eqref{polar_case_I_maxwell} and make the replacement
\be
r^2\sqrt{\frac fh}(\dot\Phi_2-\Phi_1')^2
\Rightarrow
2\zeta(\dot\Phi_2-\Phi_1')-\sqrt{\frac hf}\frac{\zeta^2}{r^2}\,.
\label{polar_electric_auxiliary}
\ee
Varying with respect to $\zeta$ gives $\zeta=r^2\sqrt{f/h}(\dot\Phi_2-\Phi_1')$. Using the identity $\dot\Phi_2-\Phi_1'=(\dot\Phi_3-\Phi_1)'-\partial_t(\Phi_3'-\Phi_2)$ and integrating by parts, we obtain
\begin{align}
L_{F^2}={}&
\frac{l(l+1)}{\sqrt{hf}}
\left(\dot\Phi_3-\Phi_1-\frac{\sqrt{hf}}{l(l+1)}\zeta'\right)^2
\nonumber\\
&-l(l+1)\sqrt{hf}
\left(\Phi_3'-\Phi_2-\frac{\dot\zeta}{l(l+1)\sqrt{hf}}\right)^2
\nonumber\\
&+\frac{\dot\zeta^2}{l(l+1)\sqrt{hf}}
-\frac{\sqrt{hf}}{l(l+1)}\zeta'^2
-\sqrt{\frac{h}{f}}\frac{\zeta^2}{r^2}\,.
\label{polar_case_I_electric_squares}
\end{align}
Since $\mathcal R=0$ on this background, only $L_{F^2}$ contributes to the $\Phi_1$ and $\Phi_3$ equations. Solving the former and integrating the latter once with respect to $r$, we find
\bea
&&\dot\Phi_3-\Phi_1 = \frac{\sqrt{hf}}{l(l+1)}\zeta'\,,\nn\\
&&l(l+1)\sqrt{hf}\,(\Phi_3'-\Phi_2)-\dot\zeta = C(t)\,,
\label{polar_flux_I}
\eea
where $C(t)$ is independent of $r$. We consider localized perturbations for which $\Phi_3'-\Phi_2$ and $\dot\zeta$ vanish at spatial infinity. Equation~\eqref{polar_flux_I} then implies $C(t)=0$ throughout the exterior, and both squares in Eq.~\eqref{polar_case_I_electric_squares} vanish. Given $\Phi_2$ from Eq.~\eqref{polar_radial_amplitude}, we integrate the second equation in Eq.~\eqref{polar_flux_I} with the prescribed radial boundary data to reconstruct $\Phi_3$. The first equation then determines $\Phi_1$.

After substitution of the metric constraints, the coefficient of $K'^2$ is proportional to $f+rfh'/h-1$ and vanishes. Integrating by parts cancels the remaining mixed terms between $\psi$ and $\sigma$. Introducing $\vec{\psi}=(\psi,\zeta,\sigma)^{\rm T}$, we obtain the reduced quadratic Lagrangian
\be
\frac{L_{lm}^{\mathrm{even}}}{\sqrt{h/f}}
=\dot{\vec{\psi}}^{\rm T}\mathbf K\dot{\vec{\psi}}
+(\vec{\psi}')^{\rm T}\mathbf G\vec{\psi}'
+\vec{\psi}^{\rm T}\mathbf M\vec{\psi}\,.
\label{polar_matrices_I}
\ee
The matrices are diagonal. The kinetic and potential coefficients are
\begin{align}
K_{11}&=\frac{(1+\ell_1)\bigl[l(l+1)-2\bigr]}
{h\,l(l+1)\bigl[1+l(l+1)-3f\bigr]^2},
\nonumber\\
K_{22}&=\frac{1}{h\,l(l+1)},
\quad
K_{33}=\frac{3\ell_1^2r^2}{h(1+\ell_1)} \,,\nn\\
M_{11}&=-\frac{(1+\ell_1)\bigl[l(l+1)-2\bigr]^2}
{r^2\bigl[1+l(l+1)-3f\bigr]^3},
\quad
M_{22}=-\frac{1}{r^2}\,,
\nonumber\\
M_{33}&=-\frac{3\ell_1^2l(l+1)}{1+\ell_1}
-2\alpha\ell_1^2r^2.\label{polar_M_I}
\end{align}
The radial gradient matrix satisfies
\be
\mathbf G=-hf\,\mathbf K \,.\label{polar_G_I}
\ee

\subsubsection{Mode with $l=1$}

For $l=1$, the trace-free tensor harmonic vanishes identically. We impose $j_t=j_r=0$ and use the remaining gauge freedom to set $K=-\ell_1\sigma/(1+\ell_1)$. The lapse and shift constraints then reduce to
\bea
&&rf\left(H_2+\frac{\ell_1}{1+\ell_1}\sigma\right)'
+2\left(H_2+\frac{\ell_1}{1+\ell_1}\sigma\right)=0\,,\nn\\
&&H_1=-r\left(\dot H_2+\frac{\ell_1}{1+\ell_1}\dot\sigma\right)\,.
\label{polar_dipole_metric}
\eea
Using $(rf)'=1$, the first equation gives $H_2+\ell_1\sigma/(1+\ell_1)\propto(rf)^{-2}$. Setting the homogeneous contribution to zero in the center-of-mass frame, we obtain
\be
H_2=-\frac{\ell_1}{1+\ell_1}\sigma\,,\qquad H_1=0\,.
\ee
Equation~\eqref{polar_radial_amplitude} then gives
\be
\Phi_2=\frac{\sigma}{2(1+\ell_1)\sqrt f}\,.
\ee
Eliminating $\Phi_1$ and $\Phi_3$ using Eq.~\eqref{polar_flux_I} with $l=1$ and $C(t)=0$, we obtain the reduced quadratic Lagrangian
\bea
\sqrt{\frac{f}{h}} L_{1m}^{\mathrm{even}}
&=&\frac{\dot\zeta^2}{2h}-\frac{f}{2}\zeta'^2-\frac{\zeta^2}{r^2}
-2\alpha\ell_1^2r^2\sigma^2
\nn\\
&&+\frac{3\ell_1^2}{1+\ell_1}
\left(\frac{r^2}{h}\dot\sigma^2-r^2f\sigma'^2-2\sigma^2\right)
\,.
\label{polar_dipole_I}
\eea
The dipole thus retains both the electric mode $\zeta$ and the norm fluctuation $\sigma$. Only the former has a counterpart in the odd-parity dipole.

\subsubsection{Mode with $l=0$}

For $l=0$, the angular vector harmonic vanishes, so $\Phi_3$ is absent. Varying the action with respect to $\Phi_1$ after the replacement~\eqref{polar_electric_auxiliary} gives $\zeta'=0$. Since the background field strength vanishes, we impose the boundary condition $\zeta\to0$ at spatial infinity, which implies $\zeta=0$ throughout the exterior. We use the radial gauge freedom to impose $K=-\ell_1\sigma/(1+\ell_1)$. The lapse and shift constraints then yield
\bea
&&\left[rf\left(H_2+\frac{\ell_1}{1+\ell_1}\sigma\right)\right]'=0\,,\nn\\
&&\dot H_2+\frac{\ell_1}{1+\ell_1}\dot\sigma=0\,.
\label{polar_monopole_metric_I}
\eea
It follows that $rf[H_2+\ell_1\sigma/(1+\ell_1)]$ is a constant proportional to the mass perturbation. At fixed mass, we therefore have $H_2=-\ell_1\sigma/(1+\ell_1)$. Substituting these constraints into Eq.~\eqref{polar_original_I}, we obtain
\be
\sqrt{\frac{f}{h}} L_{00}^{\mathrm{even}}
=\frac{3\ell_1^2r^2}{1+\ell_1}
\left(\frac{\dot\sigma^2}{h}-f\sigma'^2\right)-2\alpha\ell_1^2r^2\sigma^2\,.
\label{polar_monopole_I}
\ee
Thus, even at fixed mass, the monopole sector retains one propagating degree of freedom associated with the vector-norm perturbation $\sigma$ for $\ell_1\ne0$, in contrast to GR.

\subsubsection{Stability conditions}

For $\ell_1\ne0$, the even-parity sector contains three propagating degrees of freedom for $l\geq2$, two for $l=1$, and one for $l=0$. The gravitational mode $\psi$ and the vector mode $\zeta$ first appear at $l=2$ and $l=1$, respectively, just as their odd-parity counterparts do. The additional mode $\sigma$, which describes fluctuations of the vector norm, propagates for all $l$, including the monopole.
Comparing Eqs.~\eqref{polar_dipole_I} and~\eqref{polar_monopole_I} with Eq.~\eqref{polar_matrices_I}, we find that the coefficients of each surviving mode retain the same form at low multipoles. We can therefore analyze all multipoles together by retaining only the entries of $\vec{\psi}$, $\mathbf K$, $\mathbf G$, and $\mathbf M$ corresponding to the modes present at each $l$.

\paragraph{No-ghost conditions.}
Since the kinetic matrix is diagonal, the absence of ghosts requires
\be
\begin{aligned}
K_{11}&>0\qquad (l\geq2)\,,\\
K_{22}&>0\qquad (l\geq1)\,,\\
K_{33}&>0\qquad (l\geq0)\,.
\end{aligned}
\label{polar_no_ghost_I}
\ee
The coefficient $K_{22}$ is positive throughout the exterior. Although $K_{11}$ is proportional to $1+\ell_1$ and $K_{33}$ to its inverse, both have the same sign. Hence all three inequalities reduce to
\be
\ell_1>-1\,.
\label{polar_case_I_bound}
\ee
Thus the additional degree of freedom imposes no further no-ghost condition beyond the odd-parity bound~\eqref{odd_case_I_bound}.

\paragraph{Radial gradient stability.}
Equation~\eqref{polar_G_I} holds for every propagating amplitude. The squared radial speeds measured by a static observer are therefore
\be
c_{r,i}^2=-\frac{G_{ii}}{hfK_{ii}}=1\,,
\label{polar_radial_speeds_I}
\ee
where $i$ labels the modes present at the given $l$.

\paragraph{Angular gradient stability.}
Taking the large-$l$ limit at fixed radius and nonzero radial wave number, we obtain
\be
c_{\Omega,i}^2=-\lim_{l\to\infty}
\frac{r^2M_{ii}}{h\,l(l+1)K_{ii}}=1\,,
\quad i=1,2,3\,.
\label{polar_angular_speeds_I}
\ee
The case of strictly tangential propagation requires some care. For a Fourier mode proportional to $e^{i(kr-\omega t)}$, reconstructing $\Phi_3$ from $\Phi_3'$ involves division by $ik$. We therefore set $k=0$ directly in Eq.~\eqref{polar_original_I}, before eliminating $\Phi_3$. In the limit $l\to\infty$ with $\omega/l$ fixed, the leading terms in the $\Phi_1$ and $H_0$ equations give
\bea
\dot\Phi_3-\Phi_1&=&0\,,\nn\\
H_2+K+\frac{2\ell_1}{1+\ell_1}\sigma&=&0\,.
\eea
Substituting these relations together with Eq.~\eqref{polar_radial_amplitude} into Eq.~\eqref{polar_original_I} and retaining the leading terms of order $\omega^2$ and $l(l+1)$, we obtain the following quadratic form in Fourier space, up to an overall positive factor,
\bea
&&\left(\frac{r^2\omega^2}{h}-l(l+1)\right)
\Bigg[(1+\ell_1)\left|H_2+\frac{\ell_1}{1+\ell_1}\sigma\right|^2
\nn\\
&&+\frac{3\ell_1^2}{1+\ell_1}|\sigma|^2
+\frac14|H_2+\sigma|^2\Bigg]\,.
\label{polar_tangential_I}
\eea
Here $|\cdot|^2$ denotes the squared modulus of a Fourier amplitude. Under Eq.~\eqref{polar_case_I_bound}, the expression in square brackets is positive definite in $H_2$ and $\sigma$. Both independent amplitudes in Eq.~\eqref{polar_tangential_I} therefore obey $\omega^2/h=l(l+1)/r^2$ at leading order. The strictly tangential calculation thus gives the same propagation speed as Eq.~\eqref{polar_angular_speeds_I} and imposes no additional bound.

\paragraph{Stability at finite $l$.}
The propagation speeds are independent of $\alpha$, so the short-wavelength analysis alone cannot constrain the vector potential. To examine its effect at finite $l$, we return to Eq.~\eqref{polar_M_I}. Since $0<f<1$ throughout the exterior, Eq.~\eqref{polar_case_I_bound} ensures $M_{11}<0$ for $l\geq2$. We also have $M_{22}<0$ for $l\geq1$. Only $M_{33}$ depends on $\alpha$, and for all $l\geq0$ it can be written as
\be
M_{33}=-\frac{3\ell_1^2}{1+\ell_1}
\left[l(l+1)+r^2m_\sigma^2\right]\,,
\ee
where $m_\sigma^2=2\alpha(1+\ell_1)/3$ is the effective squared mass of $\sigma$. Since the angular contribution vanishes for $l=0$, the condition $M_{33}\leq0$ for all multipoles requires $\alpha\geq0$.

Following the same energy argument as in the odd-parity sector, we find that the canonical energy is nonnegative for all multipoles provided that $\ell_1>-1$ and $\alpha\geq0$. Under the same boundary conditions, exponentially growing finite-energy modes are therefore excluded. For $\alpha<0$, the negative squared mass of $\sigma$ leads to a long-wavelength tachyonic instability in the asymptotic region.

Combining the above results, we obtain the stability conditions for all even-parity modes in Case~I with nonvanishing coupling,
\be
\ell_1>-1\,,\qquad \alpha\geq0\,.
\label{polar_case_I_stability_range}
\ee
The bound on $\ell_1$ coincides with that obtained in the odd-parity sector~\eqref{odd_case_I_bound}. Hence, the additional degree of freedom associated with $\sigma$ imposes no further restriction on the Ricci-scalar coupling, while the condition $\alpha\geq0$ ensures the absence of tachyonic instabilities. At $\ell_1=0$, all terms involving $\sigma$ vanish from the reduced quadratic Lagrangian, and the stability conditions become independent of $\alpha$.

\subsection{Case II: $A^\mu A^\nu{\cal R}_{\mu\nu}$}

Setting $\ell_1=0$ in Eq.~\eqref{HN}, we obtain the quadratic Lagrangian
\begin{widetext}
\begin{align}
L_{lm}^{\mathrm{even}}={}&(1+\ell_2)L_{\rm GR}+L_{F^2}
-2\alpha\ell_2^2r^2\sqrt{\frac{h}{f}}\,\sigma^2
+\ell_2\sqrt{\frac{h}{f}}\,\Bigg\{
\frac{H_0^2}{2}
+H_0\bigg[-\bigl(l(l+1)+1\bigr)H_2
\nonumber\\
&-l(l+1)K
+2l(l+1)\sqrt f\left(\Phi_3'+\frac{\Phi_3}{r}\right)
-2(f+rf')\sigma-\frac{r}{2}(8f+rf')\sigma'-fr^2\sigma''\bigg]
\nonumber\\
&-\frac{2f}{h}H_1^2
+\frac{2l(l+1)\sqrt f}{h}H_1(\dot\Phi_3-\Phi_1)
+\frac{fr}{h}H_1\left[\left(\frac{rh'}{h}-4\right)\dot\sigma-2r\dot\sigma'\right]
\nonumber\\
&+\frac{r^2}{h}\left(2\dot H_2\dot K+\dot K^2-\dot H_2\dot\sigma\right)
+\frac{2r\sqrt f}{h}\Phi_1
\left[-2\dot H_2+\left(2-\frac{rh'}{h}\right)\dot K+2r\dot K'\right]
\nonumber\\
&+\frac{H_2^2}{2}+l(l+1)H_2(\sigma-K)
+\frac{fr}{2}\left(4+\frac{rh'}{h}\right)H_2'\sigma
+\frac{fh'r^2}{h}K'\sigma+2fr^2K'\sigma'
\nonumber\\
&+l(l+1)\sqrt f\left[
\Phi_3\left(\left(\frac{2}{r}+\frac{h'}{h}\right)H_2+\frac{h'}{h}K\right)
+2K\Phi_3'\right]
+r^2\Big(-\frac{fh''}{2h}+\frac{f(h')^2}{4h^2}
\nonumber\\
&-\frac{f'h'}{4h}
-\frac{f'}{r}\Big)
\left[\frac{H_2^2}{2}-2H_2\sigma+2K\sigma+\frac{\sigma^2}{2}
-\frac{2f}{h}H_1^2+\frac{4\sqrt f}{h}\Phi_1H_1\right]
\nonumber\\
&+2l(l+1)\Phi_3^2\Big(\frac{1-f}{r^2}-\frac{f'}{2r}
-\frac{fh'}{2rh}\Big)
-\frac{2r^2}{h}\Phi_1^2
\left(\frac{f(h')^2}{4h^2}-\frac{fh''}{2h}-\frac{f'h'}{4h}
-\frac{fh'}{rh}\right)
\Bigg\},
\label{polar_original_II}
\end{align}
\end{widetext}
where $L_{\rm GR}$ and $L_{F^2}$ are given in Eqs.~\eqref{polar_gr_explicit} and~\eqref{polar_case_I_maxwell}, respectively. 

In Case~I, the coupling between the metric and the vector perturbations in the lapse constraint could be absorbed into a combination of the metric amplitudes and $\sigma$. Here the constraint also involves $\Phi_3$ and $\Phi_3'$. We first show how to absorb both contributions into redefined metric amplitudes.

\subsubsection{Modes with \texorpdfstring{$l\geq2$}{l >= 2}}

Varying Eq.~\eqref{polar_original_II} with respect to $H_0$ gives
\bea
&&\big[(1+\ell_2)(rf)'-1\big]H_0+\big[(1+\ell_2)(rf)' +1\nn\\
&&+l(l+1)\big]H_2+\big[l(l+1)-2(1+\ell_2)(rf)'\big]K\nn\\
&&+(1+\ell_2)\big[2frH_2'-r(6f+rf')K'-2fr^2K''\big]\nn\\
&&+\ell_2\bigg[2l(l+1)\sqrt f\left(\Phi_3'+\frac{\Phi_3}{r}\right)-2(rf)'\sigma\nn\\
&&-\frac{r}{2}(8f+rf')\sigma'-fr^2\sigma''\bigg]=0\,.
\label{polar_case_II_raw_lapse}
\eea
On the background~\eqref{inftycond2}, $(1+\ell_2)(rf)'=1$, so the term proportional to $H_0$ vanishes. The remaining constraint involves both $\sigma$ and $\Phi_3$. To absorb their contributions into the metric amplitudes, we introduce
\begin{align}
\widehat H_2&=H_2-\frac{\ell_2}{2(1+\ell_2)}\sigma+2\ell_2\sqrt f\,\Phi_3',
\nonumber\\
\widehat K&=K+\frac{\ell_2}{2(1+\ell_2)}\sigma+\frac{2\ell_2\sqrt f}{r}\Phi_3.
\label{polar_case_II_metric_combinations}
\end{align}
In terms of these variables, the lapse constraint takes the Schwarzschild form with radial function $(1+\ell_2)f$. This correspondence holds for the redefined amplitudes and does not imply that the physical background is asymptotically flat. Defining
\bea
\psi&={}&2(1+\ell_2)fr(\widehat H_2-r\widehat K') \nn \\
&&+r[1+l(l+1)-3(1+\ell_2)f]\widehat K\,,
\label{polar_case_II_constraint_variable}
\eea
we rewrite Eq.~\eqref{polar_case_II_raw_lapse} as
\begin{equation}
\psi'+l(l+1)(\widehat H_2-r\widehat K')=0.
\label{polar_case_II_lapse_identity}
\end{equation}
Equations~\eqref{polar_case_II_constraint_variable} and \eqref{polar_case_II_lapse_identity} then give
\begin{align}
\widehat K&=\frac{l(l+1)\psi+2(1+\ell_2)fr\psi'}
{r\,l(l+1)\bigl[1+l(l+1)-3(1+\ell_2)f\bigr]},
\label{polar_lapse_II}\\
\widehat H_2&=r\widehat K'-\frac{\psi'}{l(l+1)}.
\label{polar_case_II_radial_metric}
\end{align}
Substitution eliminates the term linear in $H_0$. Using $h'/h=f'/f$ and $(1+\ell_2)(f+rfh'/h)=1$, the equation for $H_1$ gives
\be
\begin{aligned}
\widehat H_1&\equiv H_1+\frac{\ell_2}{(1+\ell_2)\sqrt f}(\dot\Phi_3-\Phi_1)\\
&=-\frac{r}{l(l+1)}\bigg[2\dot{\widehat H}_2-2r\dot{\widehat K}'+\left(\frac{rh'}h-2\right)\dot{\widehat K}\bigg]\,.
\end{aligned}
\label{polar_shift_II}
\ee

To isolate the gravitational contribution before eliminating the metric amplitudes, we also define
\be
\widehat H_0=H_0+\frac{\ell_2}{2(1+\ell_2)}\sigma
+\ell_2\sqrt f\,\frac{h'}h\Phi_3\,.
\ee
Let $\widehat L_{\rm GR}$ denote Eq.~\eqref{polar_gr_explicit} evaluated with $f$ replaced by $(1+\ell_2)f$ and the metric amplitudes replaced by their hatted counterparts. Up to total derivatives, Eq.~\eqref{polar_original_II} becomes
\bea
L_{lm}^{\mathrm{even}}&=&{}\sqrt{1+\ell_2}\,\widehat L_{\rm GR}
+L_{F^2}^{\rm II}
+\sqrt{\frac{h}{f}}\bigg[-\frac{3\ell_2^2r^2f}{4(1+\ell_2)}\sigma'^2
\nonumber\\
&&+\frac{\ell_2^2(3/4+\ell_2-\ell_2^2)}{(1+\ell_2)^2}
\left(\frac{r^2}{h}\dot\sigma^2-l(l+1)\sigma^2\right)
\nonumber\\
&&-2\alpha\ell_2^2r^2\sigma^2\bigg] \,,
\label{polar_case_II_completed_action}
\eea
where
\bea
L_{F^2}^{\rm II}&=&r^2\sqrt{\frac{f}{h}}\left(
\dot\Phi_2-\Phi_1'-\frac{\ell_2^2}{(1+\ell_2)\sqrt f}\dot\sigma
\right)^2
\nonumber\\
&&-l(l+1)\sqrt{hf}\left[\Phi_3'-\Phi_2+\frac{\ell_2^2}{(1+\ell_2)\sqrt f}\sigma\right]^2
\nonumber\\
&&+\frac{l(l+1)}{\sqrt{hf}}
\left(1-\frac{\ell_2^2}{1+\ell_2}\right)(\dot\Phi_3-\Phi_1)^2 \,.
\label{polar_case_II_field_strength}
\eea
Two features of Eq.~\eqref{polar_case_II_field_strength} distinguish it from the vector kinetic term in Case~I. First, the combination $\dot\Phi_2-\Phi_1'$ now mixes with $\dot\sigma$. Second, the coefficient of $(\dot\Phi_3-\Phi_1)^2$ contains the same factor $1-\ell_2^2/(1+\ell_2)$ that multiplies the vector kinetic term in the odd-parity sector.

To eliminate $\Phi_1$ algebraically, we introduce the auxiliary field $\zeta$ through the replacement
\begin{align}
&r^2\sqrt{\frac{f}{h}}\left(\dot\Phi_2-\Phi_1'
-\frac{\ell_2^2}{(1+\ell_2)\sqrt f}\dot\sigma\right)^2
\nonumber\\
&\Rightarrow
2\zeta\left(\dot\Phi_2-\Phi_1'-\frac{\ell_2^2}{(1+\ell_2)\sqrt f}\dot\sigma\right)
-\sqrt{\frac{h}{f}}\frac{\zeta^2}{r^2}.
\label{polar_electric_auxiliary_II}
\end{align}
Varying with respect to $\zeta$ gives
\be
\zeta=r^2\sqrt{\frac fh}\left(\dot\Phi_2-\Phi_1'
-\frac{\ell_2^2}{(1+\ell_2)\sqrt f}\dot\sigma\right)\,.
\ee
The auxiliary field $\zeta$ thus differs from its Case~I counterpart by a term proportional to $\dot\sigma$. For $1+\ell_2-\ell_2^2\ne0$, integration by parts and completion of the squares give
\bea
L_{F^2}^{\rm II}&=&
\frac{l(l+1)}{\sqrt{hf}}\left(1-\frac{\ell_2^2}{1+\ell_2}\right)
\bigg(\frac{\sqrt{hf}}{l(l+1)}
\frac{1+\ell_2}{1+\ell_2-\ell_2^2}\zeta'
\nonumber\\
&&-\dot\Phi_3 +\Phi_1\bigg)^2
-l(l+1)\sqrt{hf}\bigg(\Phi_3'-\Phi_2
\nonumber\\
&&+\frac{\ell_2^2}{(1+\ell_2)\sqrt f}\sigma
-\frac{\dot\zeta}{l(l+1)\sqrt{hf}}\bigg)^2
-\sqrt{\frac{h}{f}}\frac{\zeta^2}{r^2}
\nonumber\\
&&+\frac{\dot\zeta^2}{l(l+1)\sqrt{hf}}
-\frac{1+\ell_2}{1+\ell_2-\ell_2^2}\frac{\sqrt{hf}}{l(l+1)}\zeta'^2
.
\label{polar_case_II_electric_squares}
\eea
The $\Phi_1$ equation sets the first square to zero. Combining Eqs.~\eqref{polar_radial_amplitude} and~\eqref{polar_case_II_metric_combinations}, we obtain
\be
\Phi_2=\frac{\widehat H_2}{2\sqrt f}
+\frac{(2+3\ell_2)\sigma}{4(1+\ell_2)\sqrt f}
-\ell_2\Phi_3'\,.
\ee
The last term is essential when varying $\Phi_3$. At fixed $\widehat H_2$ and $\sigma$, a variation of $\Phi_3'$ induces $\delta\Phi_2=-\ell_2\,\delta\Phi_3'$, so that $\delta(\Phi_3'-\Phi_2)=(1+\ell_2)\delta\Phi_3'$. Since $1+\ell_2>0$, this constant factor divides out of the $\Phi_3$ equation. Integrating once in $r$ and including the $\Phi_1$ constraint gives
\begin{align}
\dot\Phi_3-\Phi_1&=\frac{\sqrt{hf}}{l(l+1)}
\frac{1+\ell_2}{1+\ell_2-\ell_2^2}\zeta',
\nonumber\\
\Phi_3'-\Phi_2&=\frac{\dot\zeta+C(t)}{l(l+1)\sqrt{hf}}
-\frac{\ell_2^2}{(1+\ell_2)\sqrt f}\sigma\,,
\label{polar_flux_II}
\end{align}
where $C(t)$ is independent of $r$. As in Case~I, we consider localized perturbations for which $\Phi_3'-\Phi_2$ and $\dot\zeta$ vanish at spatial infinity. Requiring in addition that $\sigma\to0$ gives $C(t)=0$. Both squares in Eq.~\eqref{polar_case_II_electric_squares} then vanish. Solving Eqs.~\eqref{polar_radial_amplitude}, \eqref{polar_case_II_metric_combinations}, and~\eqref{polar_flux_II} for $\Phi_2$ gives
\be
\begin{aligned}
2(1+\ell_2)\sqrt f\,\Phi_2={}&\widehat H_2-\frac{2\ell_2\dot\zeta}{l(l+1)\sqrt h}+\left[1+\frac{\ell_2+4\ell_2^3}{2(1+\ell_2)}\right]\sigma\,.
\end{aligned}
\label{polar_case_II_reconstruction}
\ee

We then integrate the second relation in Eq.~\eqref{polar_flux_II} with compatible radial data to obtain $\Phi_3$. The first relation determines $\Phi_1$. Equations~\eqref{polar_case_II_metric_combinations} and \eqref{polar_shift_II} recover $K$, $H_2$, and $H_1$. After substitution of the metric constraints, the coefficient of $\widehat K'^2$ vanishes by virtue of $(1+\ell_2)(f+rfh'/h)=1$. The prefactor $\sqrt{1+\ell_2}$ of $\widehat L_{\rm GR}$ restores the measure $\sqrt{h/f}$. For $\vec{\psi}=(\psi,\zeta,\sigma)^{\rm T}$, the reduced quadratic Lagrangian reads
\be
\sqrt{\frac{f}{h}} L_{lm}^{\mathrm{even}}
=\dot{\vec{\psi}}^{\rm T}\mathbf K\dot{\vec{\psi}}
+(\vec{\psi}')^{\rm T}\mathbf G\vec{\psi}'
+\vec{\psi}^{\rm T}\mathbf M\vec{\psi}\,.
\label{polar_matrices_II}
\ee
All three matrices are diagonal, with entries
\begin{align}
K_{11}&=\frac{l(l+1)-2}{h\,l(l+1)\bigl[1+l(l+1)-3(1+\ell_2)f\bigr]^2},
\nonumber\\
K_{22}&=\frac{1}{h\,l(l+1)},
\qquad
K_{33}=\frac{\ell_2^2(3/4+\ell_2-\ell_2^2)r^2}{h(1+\ell_2)^2},
\nonumber\\
G_{11}&=-\frac{(1+\ell_2)f\bigl[l(l+1)-2\bigr]}
{l(l+1)\bigl[1+l(l+1)-3(1+\ell_2)f\bigr]^2},
\nonumber\\
G_{22}&=-\frac{(1+\ell_2)f}{l(l+1)(1+\ell_2-\ell_2^2)},
\qquad
G_{33}=-\frac{3\ell_2^2r^2f}{4(1+\ell_2)} \,,\nn\\
M_{11}&=-\frac{\bigl[l(l+1)-2\bigr]^2}
{r^2\bigl[1+l(l+1)-3(1+\ell_2)f\bigr]^3},
\quad
M_{22}=-\frac{1}{r^2},
\nonumber\\
M_{33}&=-\frac{\ell_2^2(3/4+\ell_2-\ell_2^2)}{(1+\ell_2)^2}l(l+1)
-2\alpha\ell_2^2r^2.
\end{align}
The three modes again decouple at quadratic order. In contrast to Case~I, $\mathbf G$ is no longer proportional to $\mathbf K$. In particular, the factor $3/4+\ell_2-\ell_2^2$ enters both the kinetic and angular gradient terms of $\sigma$ but is absent from its radial gradient term.

\subsubsection{Mode with $l=1$}

As in Case~I, the factor $l(l+1)-2$ in $K_{11}$ vanishes at the dipole. We impose $j_t=j_r=0$ and use the remaining gauge freedom to set $\widehat K=0$, i.e.,
\be
K=-\frac{\ell_2}{2(1+\ell_2)}\sigma-\frac{2\ell_2\sqrt f}{r}\Phi_3\,.
\ee
The lapse and shift constraints reduce to
\begin{align}
(1+\ell_2)rf\,\widehat H_2'+2\widehat H_2&=0,
\nonumber\\
\widehat H_1&=-r\dot{\widehat H}_2.
\label{polar_dipole_metric_II}
\end{align}
Since $(1+\ell_2)(rf)'=1$, the homogeneous solution for $\widehat H_2$ is proportional to $(rf)^{-2}$. Setting its coefficient to zero in the center-of-mass frame gives $\widehat H_2=\widehat H_1=0$. Equation~\eqref{polar_case_II_reconstruction} then determines $\Phi_2$ with $l=1$. Eliminating $\Phi_1$ and $\Phi_3$ using Eq.~\eqref{polar_flux_II} with $C(t)=0$, we obtain
\begin{align}
\frac{L_{1m}^{\mathrm{even}}}{\sqrt{h/f}}
=&{}\frac{\dot\zeta^2}{2h}-\frac{(1+\ell_2)f}{2(1+\ell_2-\ell_2^2)}\zeta'^2
-\frac{3\ell_2^2r^2f}{4(1+\ell_2)}\sigma'^2
\nonumber\\
&+\frac{\ell_2^2(3/4+\ell_2-\ell_2^2)}{(1+\ell_2)^2}
\left(\frac{r^2}{h}\dot\sigma^2-2\sigma^2\right)
-\frac{\zeta^2}{r^2} \nonumber\\
&
-2\alpha\ell_2^2r^2\sigma^2.
\label{polar_dipole_II}
\end{align}

\subsubsection{Mode with $l=0$}

Equation~\eqref{polar_flux_II} was derived by dividing by $l(l+1)$ and hence does not apply to the monopole. For $l=0$, the angular vector harmonic vanishes and $\Phi_3$ is absent. We use the radial gauge freedom to set $\widehat K=K+\ell_2\sigma/[2(1+\ell_2)]=0$. The remaining metric combinations are
\be
\widehat H_1=H_1-\frac{\ell_2\Phi_1}{(1+\ell_2)\sqrt f}\,,\quad
\widehat H_2=H_2-\frac{\ell_2\sigma}{2(1+\ell_2)}\,.
\ee
After the replacement~\eqref{polar_electric_auxiliary_II}, variation with respect to $\Phi_1$ at fixed $\widehat H_1$ gives $\zeta'=0$. Imposing $\zeta\to0$ at spatial infinity then sets $\zeta=0$ throughout the exterior. The lapse and shift constraints yield
\be
\left[(1+\ell_2)rf\,\widehat H_2\right]'=0\,,\qquad
\dot{\widehat H}_2=0\,.
\label{polar_monopole_metric_II}
\ee
The constant $(1+\ell_2)rf\,\widehat H_2$ is proportional to the mass perturbation. At fixed mass, $\widehat H_2=0$, and the reduced quadratic Lagrangian becomes
\bea
\frac{L_{00}^{\mathrm{even}}}{\sqrt{h/f}}&
=&\frac{\ell_2^2(3/4+\ell_2-\ell_2^2)r^2}{h(1+\ell_2)^2}\dot\sigma^2
-\frac{3\ell_2^2r^2f}{4(1+\ell_2)}\sigma'^2
\nn\\
&&
-2\alpha\ell_2^2r^2\sigma^2 \,.
\label{polar_monopole_II}
\eea
Thus, as in Case~I, only $\sigma$ propagates in the monopole sector. Equation~\eqref{polar_monopole_II} provides a direct test of its stability without any contribution from the gravitational or vector mode.

\subsubsection{Stability conditions}

For $\ell_2\ne0$ and nondegenerate kinetic terms, the mode content is the same as in Case~I. Equations~\eqref{polar_dipole_II} and~\eqref{polar_monopole_II} again reproduce the corresponding entries of the matrices in Eq.~\eqref{polar_matrices_II}. We therefore apply the same analysis to all multipoles.

\paragraph{No-ghost conditions.}
The background condition $1+\ell_2>0$ ensures $K_{11}>0$. For the vector polarization, the coefficient of $(\dot\Phi_3-\Phi_1)^2$ in Eq.~\eqref{polar_case_II_field_strength} must be positive,
\begin{equation}
1-\frac{\ell_2^2}{1+\ell_2}>0
\quad\Leftrightarrow\quad
\frac{1-\sqrt{5}}{2}<\ell_2<\frac{1+\sqrt{5}}{2}.
\label{polar_case_II_vector_bound}
\end{equation}
This reproduces the odd-parity bound~\eqref{odd_case_II_bound}. Its origin is less apparent in the reduced action because $K_{22}$ is positive throughout the exterior. When $\zeta$ is used as the dynamical variable, the factor in Eq.~\eqref{polar_case_II_vector_bound} enters the denominator of $G_{22}$ through the first relation in Eq.~\eqref{polar_flux_II}. The reduction breaks down when this factor vanishes.

The vector-norm mode imposes a stronger condition. For $\ell_2\ne0$, positivity of $K_{33}$ requires
\be
\frac34+\ell_2-\ell_2^2>0
\quad\Leftrightarrow\quad
-\frac12<\ell_2<\frac32\,.
\label{polar_case_II_bound}
\ee
This restriction already follows from the monopole action~\eqref{polar_monopole_II}. At either endpoint the kinetic term of $\sigma$ vanishes, while its radial gradient coefficient remains finite and nonzero at each fixed radius outside the horizon.

\paragraph{Radial gradient stability.}
Using $c_{r,i}^2=-G_{ii}/(hfK_{ii})$ for each propagating amplitude, we find
\begin{equation}
\begin{aligned}c_{r,\psi}^2&=1+\ell_2,
\qquad
c_{r,\zeta}^2=\frac{1+\ell_2}{1+\ell_2-\ell_2^2},
\\
c_{r,\sigma}^2&=\frac{3(1+\ell_2)}{3+4\ell_2-4\ell_2^2}.\end{aligned}
\label{polar_case_II_speeds}
\end{equation}
The radial speeds of the gravitational and vector modes coincide with their odd-parity counterparts in Eq.~\eqref{odd_case_II_speeds}. All three squared speeds are positive under Eq.~\eqref{polar_case_II_bound}. For $0<1+\ell_2-\ell_2^2<1/4$, the odd-parity stability conditions still hold, but $K_{33}<0$ and $c_{r,\sigma}^2<0$. The $\sigma$ mode then exhibits both a ghost and a radial gradient instability.

\paragraph{Angular gradient stability.}
At fixed exterior radius and nonzero radial wave number, the large-$l$ limit gives
\be
c_{\Omega,i}^2=-\lim_{l\to\infty}\frac{r^2M_{ii}}{h\,l(l+1)K_{ii}}=1\,,
\qquad i=1,2,3\,.
\label{polar_angular_speeds_II}
\ee
For strictly tangential propagation, we return to Eq.~\eqref{polar_case_II_completed_action} before reconstructing $\Phi_3$ from $\Phi_3'$. For perturbations proportional to $e^{i(kr-\omega t)}$, we set $k=0$ and take $l\to\infty$ with $\omega/l$ fixed. At leading order, the $\Phi_1$ and $H_0$ equations give
\be
\dot\Phi_3-\Phi_1=0\,,\qquad \widehat H_2+\widehat K=0\,.
\ee
Using Eq.~\eqref{polar_radial_amplitude}, we obtain the following principal quadratic form up to an overall positive factor,
\bea
&
\Big(\left|H_2-\frac{\ell_2}{2(1+\ell_2)}\sigma\right|^2
+\frac14\left|H_2+\left(1-\frac{2\ell_2^2}{1+\ell_2}\right)\sigma\right|^2 \nn\\
&+\frac{\ell_2^2(3/4+\ell_2-\ell_2^2)}{(1+\ell_2)^2}|\sigma|^2\Big)\left(\frac{r^2\omega^2}{h}-l(l+1)\right)\,.
\label{polar_tangential_II}
\eea
As in Case~I, $|\cdot|^2$ denotes the squared modulus of a complex Fourier amplitude. Under Eq.~\eqref{polar_case_II_bound}, the quadratic form in square brackets is positive definite in $H_2$ and $\sigma$. Both independent tangential amplitudes therefore satisfy $\omega^2/h=l(l+1)/r^2$ at leading order. Thus, although the three radial propagation speeds generally differ, all three angular propagation speeds are unity, and no additional stability condition arises.

\paragraph{Stability at finite $l$.}
Since $0<(1+\ell_2)f<1$ in the exterior, $M_{11}<0$ for $l\geq2$ and $M_{22}<0$ for $l\geq1$. For all $l\geq0$, the potential coefficient of $\sigma$ can be written as
\be
M_{33}=-\frac{hK_{33}}{r^2}\left[l(l+1)+r^2m_\sigma^2\right]\,,
\ee
where
\be
m_\sigma^2=\frac{2\alpha(1+\ell_2)^2}{3/4+\ell_2-\ell_2^2}\,.
\label{polar_case_II_norm_mass}
\ee
For nonvanishing $\ell_2$ satisfying Eq.~\eqref{polar_case_II_bound}, $m_\sigma^2$ has the sign of $\alpha$. Following the same energy argument as in Case~I, we find that the canonical energy is nonnegative for all multipoles provided that $\alpha\geq0$. Under the same boundary conditions, exponentially growing finite-energy modes are therefore excluded. For $\alpha<0$, the negative squared mass of $\sigma$ leads to a long-wavelength tachyonic instability in the asymptotic region.

Combining the above results, we obtain the stability conditions for all even-parity modes in Case~II with nonvanishing coupling,
\be
-\frac12<\ell_2<\frac32\,,\qquad \alpha\geq0\,.
\label{polar_case_II_stability_range}
\ee
At $\ell_2=0$, all terms involving $\sigma$ vanish from the reduced quadratic Lagrangian, and the stability conditions become independent of $\alpha$.

In contrast to Case~I, the additional degree of freedom associated with $\sigma$ imposes a more stringent constraint on the Ricci-tensor coupling than that obtained in the odd-parity sector~\eqref{odd_case_II_bound}. This stronger constraint originates entirely from the positivity of the kinetic coefficient $K_{33}$ and would be missed if the fixed-norm condition $\delta X=0$ were imposed, as in Ref.~\cite{Liu:2026cxs}.

\section{Conclusions} \label{conclusion}

In this work, we have investigated the dynamical stability of two classes of exact black-hole solutions with purely radial vector fields in massive HN theory. For both the Ricci-scalar and Ricci-tensor couplings, we have derived the quadratic Lagrangians for odd- and even-parity perturbations and obtained the stability conditions for all multipoles throughout the black-hole exterior. For $l\geq2$ and nonvanishing couplings, we have identified two propagating degrees of freedom in the odd-parity sector and three in the even-parity sector in both cases. In particular, fluctuations of the vector norm, which vanish identically at linear order in the odd-parity sector, constitute an additional propagating degree of freedom in the even-parity sector that would be absent under the fixed-norm condition $\delta(A^2)=0$~\cite{Liu:2026cxs}. While the stability of this additional mode leaves the bound on the Ricci-scalar coupling unchanged, it imposes a more stringent constraint on the Ricci-tensor coupling than that obtained from the odd-parity sector alone.

Combining the stability conditions from both parity sectors, we obtain the following theoretical constraints on spontaneous Lorentz symmetry breaking in the strong-field regime:
\bea
{\rm Case\ I}\ (A^2{\cal R}): && \ell_1>-1\,,\\
{\rm Case\ II}\ (A^\mu A^\nu {\cal R}_{\mu\nu}): && -\frac12<\ell_2<\frac32\,.
\eea
For nonvanishing couplings within these parameter ranges and $\alpha\geq0$, both classes of black holes are free from ghost, gradient, and tachyonic instabilities at quadratic order. Under the boundary conditions adopted in this work, the nonnegativity of the perturbation energy further excludes exponentially growing finite-energy modes. Our results thus demonstrate that imposing the fixed-norm condition, as in Ref.~\cite{Liu:2026cxs}, can conceal dynamical instabilities associated with fluctuations of the vector norm. Although the resulting constraints on the Lorentz-violating parameters are considerably weaker than those imposed by Solar-System tests, both classes of black holes remain dynamically viable at quadratic order throughout the observationally allowed parameter ranges. These results strengthen the theoretical basis for using compact objects as strong-field probes of spontaneous Lorentz symmetry breaking.

Beyond the quadratic analysis presented here, it would be interesting to investigate the possible emergence of strong coupling on black-hole backgrounds with purely radial vector fields, in light of recent studies of nonminimally coupled vector-tensor theories~\cite{Hell:2024xbv,DeFelice:2025ykh,vandeBruck:2025aaa,DeFelice:2026tjx}. The role of nonminimal curvature couplings in the vacuum stability and nonlinear evolution of self-interacting vector fields~\cite{Coates:2022qia,Coates:2023dmz,Unluturk:2023qgk,Barausse:2022rvg,Coates:2022nif,Zhu:2026hxm,Bailey:2026clx} also deserves further investigation.

From an observational perspective, the two classes of compact objects with purely radial vector fields offer promising opportunities to probe spontaneous Lorentz symmetry breaking in the strong-field regime. In particular, even for black holes whose background metric coincides with the Schwarzschild solution in GR, the presence of additional dynamical degrees of freedom may leave distinctive signatures in their quasinormal mode spectra and tidal responses. For neutron stars, it would be interesting to investigate the effects of spontaneous Lorentz symmetry breaking on their rotational and tidal properties, as well as on the approximately equation-of-state-independent I-Love-Q relations~\cite{Yagi:2013bca,Yagi:2013awa}. Future gravitational-wave and electromagnetic observations of compact objects may therefore provide complementary constraints on spontaneous Lorentz symmetry breaking and help distinguish between the two nonminimal curvature couplings.

\begin{acknowledgments}

We are grateful to Zhan-Feng Mai for useful discussions. 
S.L. were supported in part by the National Natural Science Foundation of China (No.~12105098, No.~12481540179), and by the Excellent Young Scholars Program of the Hunan Provincial Department of Education under Grant No. 25B0092. 
Z.X.Y is supported in part by the Doctoral Innovation Research Fund of Jining Normal University under Grant No.~jsbsjj202623.
H-D.L. is supported in part by National Natural Science Foundation of China Grants No.~12447134 and Postdoctoral Innovation Project of Shandong Province SDCXZG-202503036.

\end{acknowledgments}

\appendix

\section{Gauge transformations}\label{app:gauge}

Under an infinitesimal coordinate transformation generated by $\xi^\mu$, the metric and vector perturbations transform as
\be
h_{\mu\nu}\to h_{\mu\nu}+2\nabla_{(\mu}\xi_{\nu)} \,,\quad \delta A_\mu\to\delta A_\mu+\mathcal{L}_\xi A_\mu \,,
\ee
where $\mathcal{L}_\xi$ denotes the Lie derivative along $\xi^\mu$. We decompose the gauge vector as
\bea
\xi_t&=&\sum_{l,m}\alpha_{1,lm}Y_{lm}\,,\quad \xi_r=\sum_{l,m}\alpha_{2,lm}Y_{lm}\,,\nn\\
\xi_a&=&\sum_{l,m}\left(\alpha_{3,lm}D_aY_{lm}-\Lambda_{lm}E_a{}^bD_bY_{lm}\right)\,,
\eea
where $\alpha_{1,lm}$, $\alpha_{2,lm}$, and $\alpha_{3,lm}$ are the even-parity gauge functions, and $\Lambda_{lm}$ is the odd-parity gauge function. We suppress the indices $lm$ below.

In the odd-parity sector, the metric perturbations transform as
\bea
h_0&\to&h_0+\dot\Lambda\,,\nn\\
h_1&\to&h_1+\Lambda'-\frac{2}{r}\Lambda\,,\nn\\
h_2&\to&h_2+2\Lambda\,,
\label{eq:odd_gauge}
\eea
where a dot and a prime denote derivatives with respect to $t$ and $r$, respectively. Since the background vector field is purely radial, $\mathcal{L}_\xi A_\mu$ vanishes under odd-parity gauge transformations, and hence $\Psi$ is gauge invariant.

In the even-parity sector, the metric amplitudes entering Eq.~\eqref{eq:RW_gauge} transform as
\bea
j_t&\to&j_t+\alpha_1+\dot\alpha_3\,,\nn\\
j_r&\to&j_r+\alpha_2+\alpha_3'-\frac{2}{r}\alpha_3\,,\nn\\
F&\to&F+2\alpha_3\,.
\label{eq:even_gauge}
\eea
For $l\geq2$, the choices $\Lambda=-h_2/2$ and $\alpha_3=-F/2$ eliminate $h_2$ and $F$, respectively. The conditions $j_t=j_r=0$ then determine $\alpha_1$ and $\alpha_2$ uniquely, thereby completely fixing the Regge-Wheeler gauge. For $l=1$ and $l=0$, residual gauge freedoms remain and are treated separately in Secs.~\ref{Odd} and~\ref{Even}.

For the purely radial background with $\phi=1/\sqrt f$, the radial vector and metric perturbations transform as
\bea
\Phi_2&\to&\Phi_2+(\sqrt f\,\alpha_2)'\,,\nn\\
H_2&\to&H_2+2f\alpha_2'+f'\alpha_2\,.
\eea
It follows immediately that the combination $\sigma=2\sqrt f\,\Phi_2-H_2$ defined in Eq.~\eqref{polar_norm} is gauge invariant.

\section{Angular integrals of spherical harmonics}
\label{app:harmonic_integrals}

In this appendix, we summarize the angular integrals used in deriving the quadratic actions in Secs.~\ref{Odd} and~\ref{Even}. Following the conventions introduced in Sec.~\ref{sec:perturbation_decomposition}, we denote the metric, covariant derivative, and volume form of the unit two-sphere by $\Omega_{ab}$, $D_a$, and $E_{ab}$, respectively, with $E_{\theta\varphi}=\sin\theta$. Angular indices are raised and lowered with $\Omega^{ab}$ and $\Omega_{ab}$, respectively. The integration measure is $d\Omega=\sqrt{\det(\Omega_{ab})}\,d\theta\,d\varphi=\sin\theta\,d\theta\,d\varphi$. We adopt real spherical harmonics satisfying
\bea
\int d\Omega\,Y_{lm}Y_{l'm'}&=&\delta_{ll'}\delta_{mm'}\,,\\
D^aD_aY_{lm}&=&-l(l+1)Y_{lm}\,.
\eea
Since the angular integrals are diagonal in $(l,m)$, we suppress these indices below and denote $Y_{lm}$ by $Y$.

The even- and odd-parity vector harmonics satisfy
\bea
\int d\Omega\,D^aY E_a{}^bD_bY&=&0\,,\\
\int d\Omega\,D_aY D^aY&=&l(l+1)\,,\\
\int d\Omega\,(E_a{}^bD_bY)(E^{ac}D_cY)&=&l(l+1)\,.
\label{app:vector_norms}
\eea
For the even-parity tensor harmonics, we have
\bea
\int d\Omega\,Y D^aD_aY&=&-l(l+1)\,,\\
\int d\Omega\,(D^aD_aY)^2&=&l^2(l+1)^2\,,\\
\int d\Omega\,(D_aD_bY)(D^aD^bY)&=&l(l+1)[l(l+1)-1]\,.
\label{app:hessian_norm}
\eea
The last identity follows from integration by parts and the commutation relation $D^aD_aD_bY=[1-l(l+1)]D_bY$.

The trace-free even-parity and odd-parity tensor harmonics have identical norms,
\be
\begin{aligned}
&\int d\Omega\,\left|D_aD_bY+\frac{l(l+1)}{2}\Omega_{ab}Y\right|^2\\
&=\int d\Omega\,\left|E_{(a}{}^cD_{b)}D_cY\right|^2\\
&=\frac12(l-1)l(l+1)(l+2)\,.
\end{aligned}
\label{app:tensor_norms}
\ee
The antisymmetrized derivative entering the vector field strength satisfies
\be
\int d\Omega\,\left|E_{[a}{}^cD_{b]}D_cY\right|^2
=\frac12l^2(l+1)^2\,.
\label{app:curl_norm}
\ee
Here $|\cdot|^2$ denotes the contraction of a tensor with itself using $\Omega^{ab}$, and both symmetrization and antisymmetrization include a factor of $1/2$.

Equations~\eqref{app:vector_norms} and~\eqref{app:tensor_norms} show explicitly that the vector harmonics vanish for $l=0$, whereas the trace-free tensor harmonics vanish for both $l=0$ and $l=1$.

\section{Explicit expressions for $L_{\rm GR}$ and $L_{F^2}$}
\label{appevenactions}

We give the two contributions common to Eqs.~\eqref{polar_original_I} and~\eqref{polar_original_II}. In the normalization of Eq.~\eqref{polar_action_normalization}, $L_{\rm GR}$ denotes the contribution from the Einstein-Hilbert term and $L_{F^2}$ that from the vector kinetic term. We suppress the indices $lm$ and keep $h$ and $f$ independent. After angular integration and integration by parts in $t$ and $r$, we obtain, up to total derivatives,
\begin{widetext}
\begin{align}
L_{\rm GR}={}&\sqrt{\frac{h}{f}}\,\Bigg\{
-\frac{r^2}{h}\left(2\dot H_2\dot K+\dot K^2\right)+fr^2K'^2
+\frac{f+rf'-1}{2}H_0^2
+\frac{3f(1+rh'/h)-1}{2}H_2^2 \nonumber\\
&+\frac{f}{h}\left[l(l+1)+2-2f-\frac{2rfh'}{h}\right]H_1^2
+\frac{2fr}{h}H_1\left[
2\dot H_2+\left(\frac{rh'}{h}-2\right)\dot K-2r\dot K'
\right] \nonumber\\
&+H_0\bigg[
\bigl(l(l+1)+1+f+rf'\bigr)H_2
+\bigl(l(l+1)-2f-2rf'\bigr)K -r(6f+rf')K'
\nonumber\\
&+2frH_2'-2fr^2K''\bigg]
+H_2\left[
\left(l(l+1)-2f-\frac{2rfh'}{h}\right)K
-fr\left(2+\frac{rh'}{h}\right)K'
\right]\Bigg\}\,,
\label{polar_gr_explicit} \\
L_{F^2}={}&
r^2\sqrt{\frac fh}\,(\dot\Phi_2-\Phi_1')^2
+\frac{l(l+1)}{\sqrt{hf}}(\dot\Phi_3-\Phi_1)^2
-l(l+1)\sqrt{hf}\,(\Phi_3'-\Phi_2)^2 \,.
\label{polar_case_I_maxwell}
\end{align}
\end{widetext}
The three combinations in Eq.~\eqref{polar_case_I_maxwell} are individually gauge invariant, as expected from the vanishing background field strength. For $l=0$, only the first term survives.

The role of $H_0$ becomes clear once the nonminimal terms are included. In Case~I, the coefficient of $H_0^2$ in Eq.~\eqref{polar_original_I} is $\tfrac12\sqrt{h/f}\,(1+\ell_1)[(rf)'-1]$. In Case~II, the additional $H_0^2$ term in Eq.~\eqref{polar_original_II} changes this coefficient to $\tfrac12\sqrt{h/f}\,[(1+\ell_2)(rf)'-1]$. Each coefficient vanishes on its respective background. Thus $H_0$ acts as a Lagrange multiplier in both cases, yielding the constraints~\eqref{polar_case_I_raw_lapse} and~\eqref{polar_case_II_raw_lapse}.


\end{document}